\PassOptionsToPackage{table}{xcolor}
\PassOptionsToPackage{hyphens}{url}

\documentclass[sigconf,screen]{acmart}
\setcopyright{none}
\usepackage{textcomp}
\usepackage{multirow}
\usepackage{tabularx}
\usepackage{graphicx}
\usepackage[english]{babel}
\usepackage{tikz}
\usetikzlibrary{arrows.meta,positioning,calc,patterns,decorations.pathreplacing}

\usetikzlibrary{shapes.geometric,decorations.pathreplacing,calc,arrows.meta,patterns,fit,backgrounds}

\definecolor{fiber}{RGB}{31,78,140}     
\definecolor{ampfill}{RGB}{247,200,150}  
\definecolor{regenfill}{RGB}{215,215,215}
\definecolor{nodefill}{RGB}{235,241,250}
\definecolor{wtfill}{RGB}{90,120,170}    

\tikzset{
  every node/.style={font=\scriptsize, inner sep=1pt},
  fib/.style={draw=fiber, line width=0.9pt},
  fibarrow/.style={fib, -{Latex[length=3.2pt,width=3pt]}},
  drop/.style={draw=fiber, line width=0.6pt, -{Latex[length=2.6pt,width=2.4pt]}},
  tap/.style={draw=black, fill=white, minimum size=0.30cm, inner sep=0pt,
    path picture={\draw[line width=0.5pt] (path picture bounding box.north west)
                     -- (path picture bounding box.south east);}},
  amp/.style={draw=black, fill=ampfill, isosceles triangle, isosceles triangle apex angle=60,
    minimum height=0.36cm, minimum width=0.36cm, inner sep=0pt, shape border rotate=0},
  regen/.style={draw=black, fill=regenfill, rounded corners=1.5pt, minimum width=0.62cm,
    minimum height=0.55cm, align=center, font=\tiny\bfseries},
  server/.style={draw=black, fill=white, minimum width=1.05cm, minimum height=0.75cm,
    align=center, font=\tiny},
  pod/.style={draw=black, fill=nodefill, minimum width=0.66cm, minimum height=0.30cm,
    font=\tiny, inner sep=0.5pt},
  chassis/.style={draw=black, fill=nodefill, minimum width=1.45cm, minimum height=0.62cm,
    align=center, font=\tiny},
  lbl/.style={font=\tiny, text=black!75},
  zoom/.style={draw=black!55, dashed, line width=0.4pt},
  brc/.style={decorate, decoration={brace, amplitude=3pt}, draw=black!70, line width=0.4pt},
  dots/.style={font=\scriptsize, text=fiber},
}

\addto\extrasenglish{%
}

\newcommand{\Line}{\textsf{OBM}}

\author{Hannah Atmer}
\affiliation{%
 \institution{Uppsala University}
 \city{Uppsala}
 \country{Sweden}}

\author{Stefanos Kaxiras}
\affiliation{%
  \institution{Uppsala University}
  \city{Uppsala}
  \country{Sweden}}

\begin{document}
\sloppy

\title{Asymmetric Optical Broadcast Memory: Slow Fiber for Fast Prefill}

\begin{abstract}
An Optical Broadcast Memory (\Line{}) removes model weights from accelerator HBM by broadcasting them over fiber to activation-stationary accelerators, and it serves LLM decode at the throughput of an HBM baseline or better. Prefill is the harder half. A prompt brings thousands of tokens, but a pass can apply a streamed weight to only as many tokens as the accelerator keeps up with at the fiber rate: 262 at 3.2\,TB/s. Long prompts must be chunked over many passes or spread over many accelerators with context parallelism (CP).

We show that prefill on \Line{} wants a slower fiber. At the compute knee, prefill throughput does not depend on the fiber rate, so lighting $k$ times fewer wavelengths per prefill accelerator raises the tokens per pass $k$-fold for free. We call an \Line{} whose prefill lines run slower than its decode line \emph{asymmetric}. The larger batch hides CP's key--value exchange behind attention, gives the routed experts of mixture-of-experts models enough tokens to use much more of their compute, and frees wavelengths for independent lockstep sublines. Its price is on-chip capacity: the stationary activations grow with $k$, from 8\,MB at full rate to 130\,MB at $k = 16$.

On 80,000 accelerators serving Llama-3.1-405B, Llama-4-Maverick and DeepSeek-V4-Pro on ShareChat, asymmetric \Line{} with CP delivers 0.94$\times$, 0.71$\times$ and 0.88$\times$ the prefill throughput of an HBM baseline at 1.01$\times$, 1.08$\times$ and 0.99$\times$ its energy per token, prefills a 32k-token prompt in 0.06--0.34\,s, and removes 4.00--8.44\,PB of HBM. Chunking alone loses 2--9\% more throughput to attention slack and takes 2.3--3.8\,s for the same prompt. With prefix caching, chat prefill shrinks to one new token per ten output tokens; running it inside the decode line then cuts the median TTFT by up to 11$\times$ and avoids moving cached KV, but it does not raise throughput and needs a fallback pool sized for peaks.
\end{abstract}

\maketitle

\section{Introduction}
\label{sec:intro}

Serving a large language model (LLM) has two phases. \emph{Prefill} reads the prompt and builds its key--value (KV) cache; \emph{decode} then produces one token per step. Prefill applies every weight to all the tokens of a prompt and is compute-bound; decode applies every weight to one token per request and is bound by memory bandwidth~\cite{Pope2023}. Datacenters therefore increasingly run the two phases on separate pools of accelerators~\cite{Zhong2024,patel2024splitwise,mooncake}, and each pool keeps its own copy of the weights in HBM.

The Optical Broadcast Memory (\Line{})~\cite{obm} removes the weights from accelerator memory. A weights server broadcasts the model over multi-core fiber, through a tree of taps and amplifiers, into receive-only co-packaged optics on every accelerator; the accelerators keep their activations on chip and apply each weight as it streams past. For decode, \Line{} matches or exceeds the throughput of an HBM baseline and frees 4.0--8.4\,PB of HBM on an 80,000-accelerator cluster~\cite{obm}. It left prefill for future work. This paper is the prefill counterpart.

Prefill looks like a good fit for a broadcast: it needs the weights once per pass and does much work per weight. The difficulty is the other way around. A pushed stream cannot be paused, so an accelerator can apply a weight to only as many tokens as it can process at the rate the weights arrive. At 3.2\,TB/s, an H100-class accelerator keeps up with at most 262 tokens~\cite{obm}. In decode, 262 counts requests and is plenty. In prefill, it counts prompt tokens, and a 32k-token prompt needs about 130 passes on one unit, or 130 units in one pass. This paper makes three observations.

\textbf{First, slow the fiber.} At the knee, prefill throughput is set by compute, not by the fiber: an accelerator that receives its weights $k$ times slower can hold $k$ times more tokens and does the same work per second. Lighting fewer wavelengths per accelerator is therefore free in throughput, and it changes what one pass can do. The result is an \emph{asymmetric} \Line{}: its decode line keeps the full rate of the symmetric \Line{}~\cite{obm}, and its prefill lines run slower. It is not free in silicon: the tokens of a pass stay on chip, so the activation storage grows with $k$. We compute the requirement and find that it reaches 130\,MB at the largest useful slow-down.

\textbf{Second, chunk when you can, spread when you must.} A prompt longer than an accelerator's share of a pass can be chunked over several passes, or spread over several accelerators with context parallelism (CP)~\cite{liu2024ringattention}. Chunking needs no communication but keeps a long prompt on one accelerator for seconds. CP finishes the prompt in one pass but exchanges KV between the accelerators. At full fiber rate, a shard is too small to hide that exchange; with a slow fiber it hides behind attention.

\textbf{Third, prefill slack is attention.} Like decode, \Line{} runs every accelerator on a line in lockstep, and each layer's slack is sized for the most loaded one~\cite{obm}. In decode the load is KV reads, and placement balances it to within 2\%. In prefill it is causal attention, which grows with the square of the context: the late chunks of a long prompt cost far more than the early ones, and the most loaded accelerator sets the pace of all. CP balances attention by construction; chunking does not.

We keep the accelerator, fiber and energy parameters of Atmer et al.~\cite{obm}, and their metrics: throughput, power, energy per token and HBM saved. We use time to first token (TTFT) for isolated prompts as the latency metric, and leave service-level objectives (SLOs) to a separate end-to-end section. Our contributions are:
\begin{itemize}
\item We show that prefill on a push-stream memory is bounded per pass by the compute knee, and that a slower fiber raises the bound without lowering throughput; we derive when slowing pays and what on-chip capacity it requires (\autoref{sec:slow}).
\item We compare chunking with context parallelism on a lockstep line and show that CP needs the slow fiber to hide its KV exchange, but in return balances attention slack and cuts TTFT by an order of magnitude (\autoref{sec:cp}).
\item For mixture-of-experts (MoE) models we pace the shared weights and the routed experts at different rates, so that the shared stream sets the batch and the experts get enough tokens, while the busiest expert stays within its knee (\autoref{sec:moe}).
\item We evaluate the three models of Atmer et al.~\cite{obm} on 80,000 accelerators and add an end-to-end simulation of prefill and decode pools, with and without prefix caching (\autoref{sec:eval}, \autoref{sec:e2e}).
\end{itemize}
Optimizations that are not needed for the main result, such as piggybacking short prompts on the decode line, are kept apart in \autoref{sec:opt}.

\section{Background}
\label{sec:background}

\paragraph{\Line{}} In an \Line{}~\cite{obm} a weights server reads the model once per pass and injects it into an open fiber line. Taps along the line split off a share of the light and amplifiers restore it, so every chassis on the line receives the same signal. The line is a bundle of eight 16-core multi-core fiber cables, and a chassis routes one cable to each of its eight accelerators; we call an accelerator's cable its port. Each core carries 16 wavelengths at 100\,Gb/s, so a port delivers $16 \times 16 \times 100$\,Gb/s $= 3.2$\,TB/s. The accelerator has no weight memory: it keeps the activations of its tokens on chip and applies each weight as it arrives. All accelerators on a line advance in lockstep, and the server inserts a slack after each layer's attention inputs, sized for the most loaded accelerator, before streaming the next weights. Accelerators keep HBM for KV, as large as what the HBM baseline has left after its weight shard, so both hold the same KV.

\paragraph{The knee.} An accelerator fed at $B_a$ bytes/s with weights of $s_w$ bytes applies each weight to $b$ tokens at two operations per weight and token. It keeps up with the stream as long as
\begin{equation}
b \;\le\; b^* \;=\; \frac{\eta P\, s_w}{2 B_a},
\label{eq:knee}
\end{equation}
where $P$ is the peak throughput and $\eta$ the achieved fraction. With the parameters of Atmer et al.~\cite{obm}, $P = 1{,}979$\,TOPS (dense FP8), $\eta = 0.85$ and $B_a = 3.2$\,TB/s, $b^* = 262.8$ ($\lfloor b^*\rfloor = 262$ tokens; \cite{obm} rounds it to 263) for FP8 weights. Unlike an HBM accelerator, which can run past the knee and simply become compute-bound, an \Line{} accelerator cannot: beyond $b^*$ it would fall behind a stream that does not wait. As in~\cite{obm}, we leave a 5.7\% margin for jitter ($b = \mathrm{round}(0.943\,b^*) = 248$ at $k = 1$, $3{,}966$ at $k = 16$).

\paragraph{Execution models.} We use the split-port layouts of~\cite{obm}. A dense model runs tensor-parallel (TP) over the eight accelerators of a chassis: each port receives an eighth of every layer, and every accelerator holds all $b$ tokens of the chassis. A MoE model runs data-parallel attention with expert parallelism (DP-attention + EP): every accelerator receives the shared weights (attention, dense layers and shared experts) and an eighth of the routed experts, and holds its own $b$ tokens. The unit of prefill is therefore the chassis for dense models and the accelerator for MoE models.

\paragraph{Prefill.} A prompt of $C$ tokens is processed in one or more passes. Each pass computes the linear layers of its tokens as the weights stream by, and the causal attention of its tokens against all earlier tokens of the same prompt in the slack. Attention runs at the BF16 rate of FlashAttention and costs $4 L d_q$ operations per pair of query and key token, where $L$ is the number of layers and $d_q$ the query width. When the prompt is done, its KV moves to a decode accelerator over the RDMA network.

\section{Prefill on a Push Stream}
\label{sec:push}

\paragraph{A pass.} A pass streams the whole model once. For a dense model on a chassis, each port receives $W/8$ bytes, so a pass at 3.2\,TB/s takes $t_s = W/(8B_a) = 15.8$\,ms of pure weight streaming (16.5\,ms with exposed TP collectives) for Llama-3.1-405B and processes 248 tokens per chassis. Each layer's attention adds slack; the pass ends when the slowest unit on the line is done.

\paragraph{Activation-stationary execution.} The accelerator keeps the tokens of the pass on chip and lets the weights flow past them. Each arriving block of weights is applied to all $b$ tokens and then discarded; no weight is stored beyond the block in flight, and no linear-layer activation leaves the chip during a layer (V4-Pro's absorbed attention tensors are staged through local HBM during the attention slack; \autoref{sec:eval}). This is what makes the broadcast work without weight memory, and it is also what bounds a pass: the chip must hold the inputs of the layer being streamed for all its tokens, and assemble the inputs of the next one. The widest linear-layer input held on chip is 16,384 values in all three models (405B's hidden state, Maverick's dense feed-forward layers, and V4-Pro's post-$W^{UV}$ attention output; \autoref{sec:eval} details V4-Pro's absorbed-MLA staging), so with FP8 activations a double-buffered bound is
\begin{equation}
S_{\mathrm{act}} \;=\; 2\, b\, K\, s_a \;=\; 32.8\,\mathrm{KB} \times b ,
\label{eq:sram}
\end{equation}
with $K = 16{,}384$ and $s_a = 1$\,B ($32.8$\,KB in decimal units, $32$\,KiB). The residual stream and the KV cache stay in local HBM. At $b = 248$, $S_{\mathrm{act}} = 8.1$\,MB ($7.8$\,MiB). An accelerator with smaller SRAM could block-tile activations through local HBM behind a slow stream, at extra HBM traffic; here we keep layer activations on chip so a pass holds what fits in SRAM.

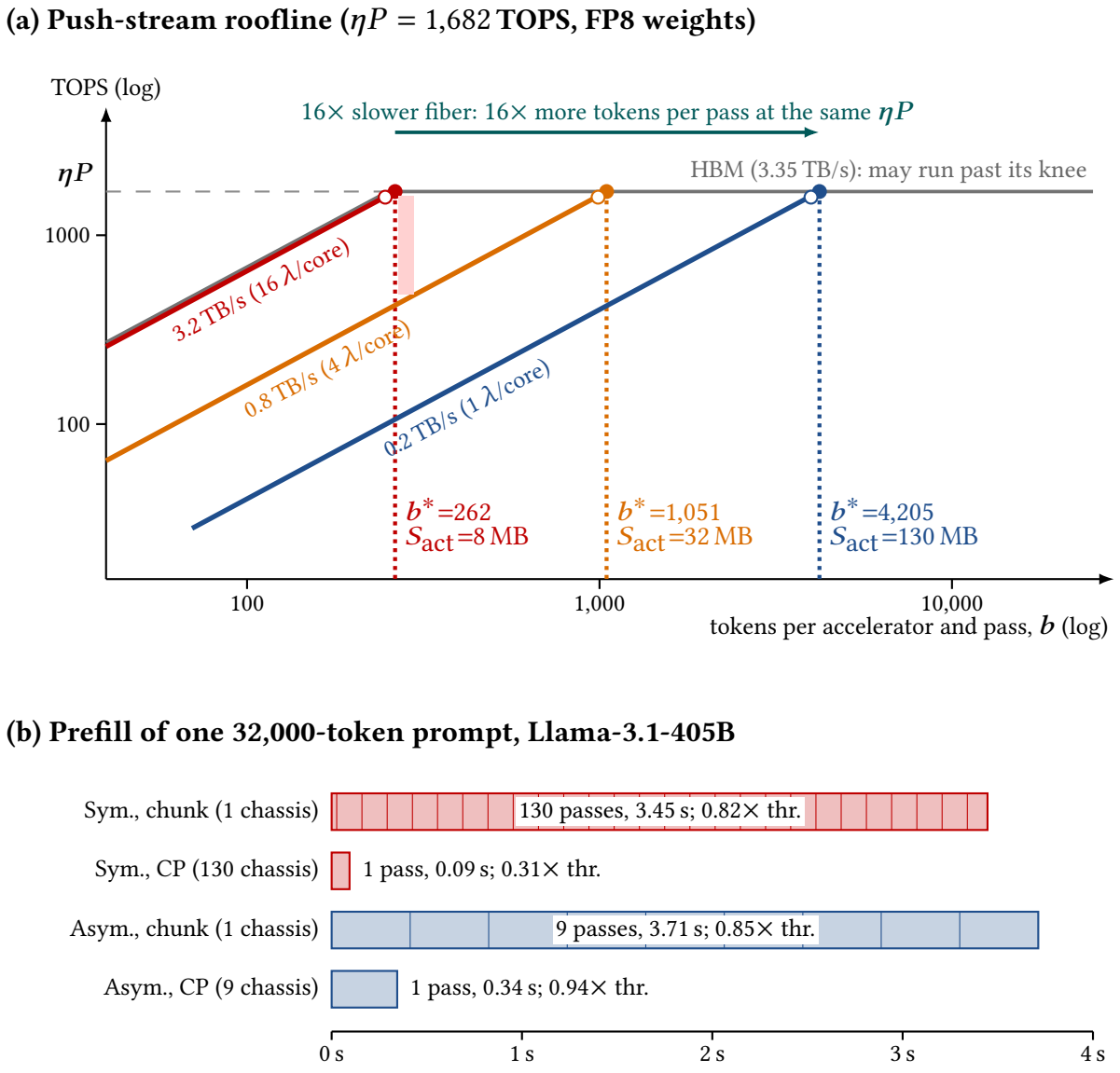
\begin{figure}[t]
\centering
\begin{tikzpicture}[x=1cm,y=1cm,font=\scriptsize]
  \node[anchor=west,font=\scriptsize\bfseries] at (0.0,3.95) {(a) Push-stream roofline ($\eta P = 1{,}682$\,TOPS, FP8 weights)};
  \draw[-{Latex[length=3pt]}] (0.75,0.00) -- (7.90,0.00) node[below left,font=\tiny,yshift=-6pt] {tokens per accelerator and pass, $b$ (log)};
  \draw[-{Latex[length=3pt]}] (0.75,0.00) -- (0.75,3.35) node[above,font=\tiny] {TOPS (log)};
  \draw (1.75,0.00) -- ++(0,-0.07) node[below,font=\tiny] {100};
  \draw (4.25,0.00) -- ++(0,-0.07) node[below,font=\tiny] {1{,}000};
  \draw (6.75,0.00) -- ++(0,-0.07) node[below,font=\tiny] {10{,}000};
  \draw (0.75,1.10) -- ++(-0.07,0) node[left,font=\tiny] {100};
  \draw (0.75,2.44) -- ++(-0.07,0) node[left,font=\tiny] {1000};
  \draw[dashed,black!45] (0.75,2.75) -- (7.75,2.75);
  \node[left,font=\tiny] at (0.70,2.87) {$\eta P$};
  \draw[black!55,line width=0.7pt] (0.75,1.68) -- (2.75,2.75) -- (7.75,2.75);
  \node[anchor=south east,font=\tiny,text=black!60] at (7.75,2.77) {HBM (3.35\,TB/s): may run past its knee};
  \draw[red!75!black,line width=1.0pt] (0.75,1.65) -- (2.80,2.75);
  \draw[red!75!black,densely dotted,line width=0.8pt] (2.80,2.75) -- (2.80,0.00);
  \fill[red!75!black] (2.80,2.75) circle (1.5pt);
  \draw[red!75!black,fill=white] (2.73,2.71) circle (1.3pt);
  \node[red!75!black,rotate=28,font=\tiny] at (1.85,2.05) {3.2\,TB/s (16\,$\lambda$/core)};
  \node[red!75!black,font=\tiny,anchor=north west,align=left] at (2.83,0.62) {$b^*{=}262$\\[-1pt]$S_{\mathrm{act}}{=}8\,\mathrm{MB}$};
  \draw[orange!85!black,line width=1.0pt] (0.75,0.84) -- (4.30,2.75);
  \draw[orange!85!black,densely dotted,line width=0.8pt] (4.30,2.75) -- (4.30,0.00);
  \fill[orange!85!black] (4.30,2.75) circle (1.5pt);
  \draw[orange!85!black,fill=white] (4.24,2.71) circle (1.3pt);
  \node[orange!85!black,rotate=28,font=\tiny] at (2.32,1.49) {0.8\,TB/s (4\,$\lambda$/core)};
  \node[orange!85!black,font=\tiny,anchor=north west,align=left] at (4.33,0.62) {$b^*{=}1{,}051$\\[-1pt]$S_{\mathrm{act}}{=}32\,\mathrm{MB}$};
  \draw[fiber,line width=1.0pt] (1.36,0.36) -- (5.81,2.75);
  \draw[fiber,densely dotted,line width=0.8pt] (5.81,2.75) -- (5.81,0.00);
  \fill[fiber] (5.81,2.75) circle (1.5pt);
  \draw[fiber,fill=white] (5.75,2.71) circle (1.3pt);
  \node[fiber,rotate=28,font=\tiny] at (3.31,1.21) {0.2\,TB/s (1\,$\lambda$/core)};
  \node[fiber,font=\tiny,anchor=north west,align=left] at (5.84,0.62) {$b^*{=}4{,}205$\\[-1pt]$S_{\mathrm{act}}{=}130\,\mathrm{MB}$};
  \fill[red!18] (2.82,2.02) rectangle (2.93,2.72);
  \draw[-{Latex[length=3pt]},teal!70!black,line width=0.7pt] (2.80,3.17) -- (5.81,3.17) node[midway,above,font=\tiny,text=teal!70!black] {$16\times$ slower fiber: $16\times$ more tokens per pass at the same $\eta P$};
  \node[anchor=west,font=\scriptsize\bfseries] at (0.0,-1.10) {(b) Prefill of one 32,000-token prompt, Llama-3.1-405B};
  \node[anchor=east,font=\tiny] at (2.30,-1.65) {Sym., chunk (1 chassis)};
  \fill[red!75!black!25] (2.350,-1.78) rectangle (7.002,-1.52);
  \draw[red!75!black,line width=0.2pt] (2.386,-1.78) -- (2.386,-1.52);
  \draw[red!75!black,line width=0.2pt] (2.565,-1.78) -- (2.565,-1.52);
  \draw[red!75!black,line width=0.2pt] (2.744,-1.78) -- (2.744,-1.52);
  \draw[red!75!black,line width=0.2pt] (2.923,-1.78) -- (2.923,-1.52);
  \draw[red!75!black,line width=0.2pt] (3.101,-1.78) -- (3.101,-1.52);
  \draw[red!75!black,line width=0.2pt] (3.280,-1.78) -- (3.280,-1.52);
  \draw[red!75!black,line width=0.2pt] (3.459,-1.78) -- (3.459,-1.52);
  \draw[red!75!black,line width=0.2pt] (3.638,-1.78) -- (3.638,-1.52);
  \draw[red!75!black,line width=0.2pt] (3.817,-1.78) -- (3.817,-1.52);
  \draw[red!75!black,line width=0.2pt] (3.996,-1.78) -- (3.996,-1.52);
  \draw[red!75!black,line width=0.2pt] (4.175,-1.78) -- (4.175,-1.52);
  \draw[red!75!black,line width=0.2pt] (4.354,-1.78) -- (4.354,-1.52);
  \draw[red!75!black,line width=0.2pt] (4.533,-1.78) -- (4.533,-1.52);
  \draw[red!75!black,line width=0.2pt] (4.712,-1.78) -- (4.712,-1.52);
  \draw[red!75!black,line width=0.2pt] (4.891,-1.78) -- (4.891,-1.52);
  \draw[red!75!black,line width=0.2pt] (5.070,-1.78) -- (5.070,-1.52);
  \draw[red!75!black,line width=0.2pt] (5.249,-1.78) -- (5.249,-1.52);
  \draw[red!75!black,line width=0.2pt] (5.428,-1.78) -- (5.428,-1.52);
  \draw[red!75!black,line width=0.2pt] (5.606,-1.78) -- (5.606,-1.52);
  \draw[red!75!black,line width=0.2pt] (5.785,-1.78) -- (5.785,-1.52);
  \draw[red!75!black,line width=0.2pt] (5.964,-1.78) -- (5.964,-1.52);
  \draw[red!75!black,line width=0.2pt] (6.143,-1.78) -- (6.143,-1.52);
  \draw[red!75!black,line width=0.2pt] (6.322,-1.78) -- (6.322,-1.52);
  \draw[red!75!black,line width=0.2pt] (6.501,-1.78) -- (6.501,-1.52);
  \draw[red!75!black,line width=0.2pt] (6.680,-1.78) -- (6.680,-1.52);
  \draw[red!75!black,line width=0.2pt] (6.859,-1.78) -- (6.859,-1.52);
  \draw[red!75!black] (2.350,-1.78) rectangle (7.002,-1.52);
  \node[font=\tiny,fill=white,inner sep=0.6pt] at (4.68,-1.65) {130 passes, 3.45\,s; 0.82$\times$ thr.};
  \node[anchor=east,font=\tiny] at (2.30,-2.07) {Sym., CP (130 chassis)};
  \fill[red!75!black!25] (2.350,-2.20) rectangle (2.477,-1.94);
  \draw[red!75!black] (2.350,-2.20) rectangle (2.477,-1.94);
  \node[anchor=west,font=\tiny] at (2.527,-2.07) {1 pass, 0.09\,s; 0.31$\times$ thr.};
  \node[anchor=east,font=\tiny] at (2.30,-2.49) {Asym., chunk (1 chassis)};
  \fill[fiber!25] (2.350,-2.62) rectangle (7.362,-2.36);
  \draw[fiber,line width=0.2pt] (2.907,-2.62) -- (2.907,-2.36);
  \draw[fiber,line width=0.2pt] (3.464,-2.62) -- (3.464,-2.36);
  \draw[fiber,line width=0.2pt] (4.021,-2.62) -- (4.021,-2.36);
  \draw[fiber,line width=0.2pt] (4.578,-2.62) -- (4.578,-2.36);
  \draw[fiber,line width=0.2pt] (5.135,-2.62) -- (5.135,-2.36);
  \draw[fiber,line width=0.2pt] (5.692,-2.62) -- (5.692,-2.36);
  \draw[fiber,line width=0.2pt] (6.248,-2.62) -- (6.248,-2.36);
  \draw[fiber,line width=0.2pt] (6.805,-2.62) -- (6.805,-2.36);
  \draw[fiber] (2.350,-2.62) rectangle (7.362,-2.36);
  \node[font=\tiny,fill=white,inner sep=0.6pt] at (4.86,-2.49) {9 passes, 3.71\,s; 0.85$\times$ thr.};
  \node[anchor=east,font=\tiny] at (2.30,-2.91) {Asym., CP (9 chassis)};
  \fill[fiber!25] (2.350,-3.04) rectangle (2.815,-2.78);
  \draw[fiber] (2.350,-3.04) rectangle (2.815,-2.78);
  \node[anchor=west,font=\tiny] at (2.865,-2.91) {1 pass, 0.34\,s; 0.94$\times$ thr.};
  \draw (2.35,-3.21) -- (7.75,-3.21);
  \draw (2.35,-3.21) -- ++(0,-0.06) node[below,font=\tiny] {0\,s};
  \draw (3.70,-3.21) -- ++(0,-0.06) node[below,font=\tiny] {1\,s};
  \draw (5.05,-3.21) -- ++(0,-0.06) node[below,font=\tiny] {2\,s};
  \draw (6.40,-3.21) -- ++(0,-0.06) node[below,font=\tiny] {3\,s};
  \draw (7.75,-3.21) -- ++(0,-0.06) node[below,font=\tiny] {4\,s};
\end{tikzpicture}
\caption{(a) On a push stream, an accelerator applies each arriving weight to $b$ tokens; it keeps up only up to the knee $b^*$ (dotted wall; shaded: weights missed beyond it at 3.2\,TB/s), while an HBM accelerator may run past its knee. Slowing the fiber from 3.2 to 0.2\,TB/s moves the knee 16-fold to the right along the same compute roof $\eta P$; the on-chip activations $S_{\mathrm{act}}$ grow alike. Open circles: the operating points ($b = 248$, 991, 3,966). (b) Time to first token of an isolated 32,000-token prompt on Llama-3.1-405B and the cluster prefill throughput relative to the HBM baseline (\autoref{tab:main}); ticks mark passes (every fifth pass in the 130-pass bar).}
\label{fig:roofline}
\end{figure}

\paragraph{Throughput does not depend on the fiber.} At the knee, a unit finishes a pass of $b^*$ tokens in the stream time $t_s = w_u/B_a$, where $w_u$ is the bytes each of its ports receives. Its token rate is
\begin{equation}
\frac{b^*}{t_s} \;=\; \frac{\eta P s_w}{2 B_a} \cdot \frac{B_a}{w_u} \;=\; \frac{\eta P\, s_w}{2\, w_u},
\label{eq:invariance}
\end{equation}
the compute roofline of its share of the model, whatever the fiber rate (\autoref{fig:roofline}a). A symmetric \Line{} at 3.2\,TB/s therefore already reaches compute-bound throughput for dense prefill. What the fiber rate changes is how many tokens a pass holds, and that decides everything else: how often a long prompt must stop between passes, how much a spread prompt must communicate, and how well MoE experts are used.

\paragraph{The symmetric \Line{}} With 248 tokens per chassis, Llama-3.1-405B reaches 0.82$\times$ the prefill throughput of the HBM baseline when it chunks long prompts (\autoref{tab:main}). About a third of the loss is linear: the 5.7\% jitter margin and the exposed TP collectives leave the linear layers at 0.94$\times$ the baseline's rate (15,030 against 16,009 tokens/s per chassis). The rest is attention slack. A 32k-token prompt needs 130 passes and 3.5\,s on one chassis (\autoref{fig:roofline}b). Spreading it over 130 chassis would finish it in one pass, but every chassis then needs the KV of the whole prompt, which takes 41\,ms over its 400\,GB/s of RDMA, two and a half times the stream time of a pass; throughput falls to 0.31$\times$. MoE models fare worse even with chunking (0.35$\times$ and 0.56$\times$), because 248 tokens per accelerator leave the routed experts almost idle (\autoref{sec:moe}).

\section{Slow Fiber: the Asymmetric \Line{}}
\label{sec:slow}

\paragraph{Symmetric and asymmetric \Line{}} In the \Line{} of Atmer et al.~\cite{obm} every line runs at the full 3.2\,TB/s per accelerator; we call it \emph{symmetric}. We call an \Line{} \emph{asymmetric} when its prefill lines run at $3.2/k$\,TB/s while its decode line keeps 3.2\,TB/s. Decode needs the full rate: a decode step streams the whole model for one token per request, so a $k$-times slower stream stretches the time between tokens $k$-fold, and keeping throughput would take $k$ times more concurrent requests and their KV, which the HBM does not hold. For MoE models the asymmetry also appears inside a prefill pass, where the shared weights stream slower than the experts (\autoref{sec:moe}).

\paragraph{Mechanism.} Each core of a cable carries 16 wavelengths. An accelerator that receives only $16/k$ of them on each of its port's 16 cores is fed at $B_a/k$, and by \autoref{eq:knee} its knee rises to $k\,b^*$ (\autoref{fig:roofline}a). A pass takes $k$ times longer and holds $k$ times more tokens; by \autoref{eq:invariance} the token rate is unchanged. The wavelengths it does not use are not wasted: a cable at $k = 16$ carries 16 independent streams, one per wavelength, and therefore 16 sublines that run in lockstep internally but not with each other. Unused receivers can be power-gated; we still bill their full bias power. The weights server reads the model once per pass for each subline.

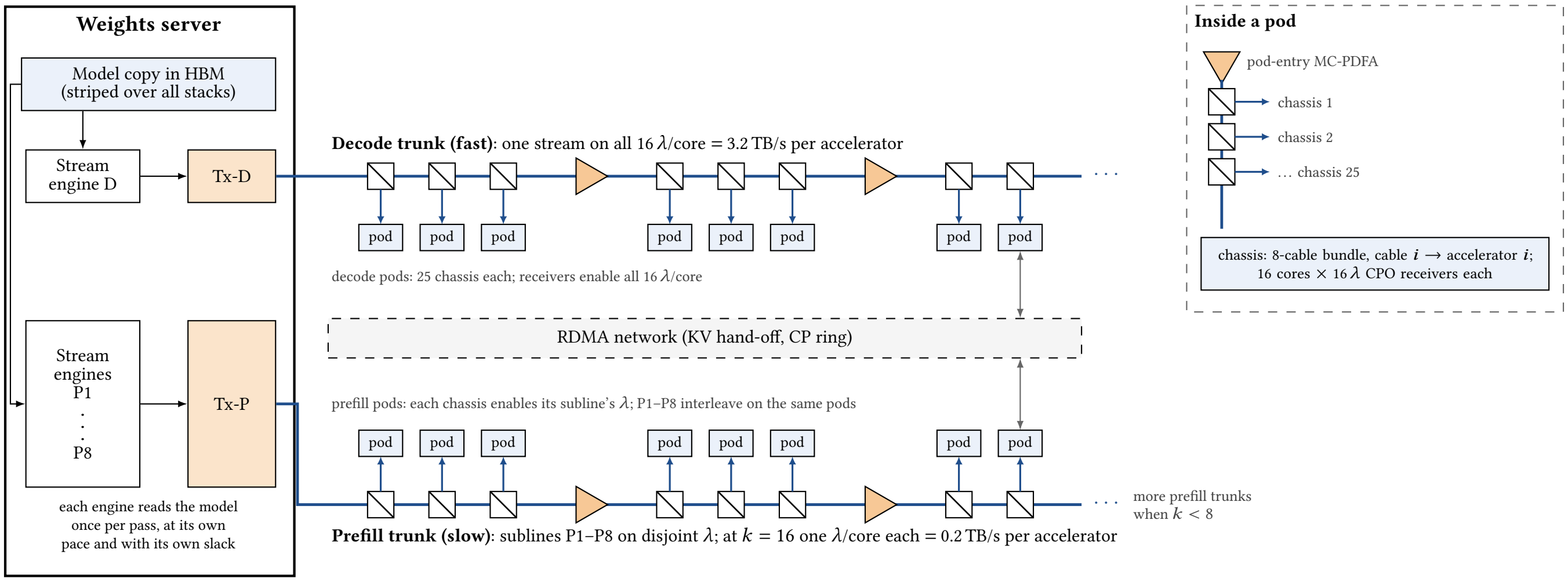
\begin{figure*}[t]
\centering
\resizebox{\textwidth}{!}{%
\begin{tikzpicture}[x=1cm,y=1cm,font=\scriptsize]
  \node[draw,thick,fill=white,minimum width=3.3cm,minimum height=6.5cm,anchor=north west] at (0,0.95) {};
  \node[anchor=north,font=\footnotesize\bfseries] at (1.65,0.88) {Weights server};
  \node[draw,fill=nodefill,minimum width=2.9cm,minimum height=0.6cm,align=center] (mem) at (1.65,0.05) {Model copy in HBM\\[-1pt] (striped over all stacks)};
  \node[draw,fill=white,minimum width=1.3cm,minimum height=0.6cm,align=center] (sd) at (0.9,-1.0) {Stream\\[-1pt] engine D};
  \node[draw,fill=white,minimum width=1.3cm,minimum height=1.9cm,align=center] (sp) at (0.9,-3.6) {Stream\\[-1pt] engines\\[-1pt] P1\\[-2pt] $\vdots$\\[-1pt] P8};
  \node[draw,fill=ampfill!50,minimum width=1.0cm,minimum height=0.6cm] (txd) at (2.6,-1.0) {Tx-D};
  \node[draw,fill=ampfill!50,minimum width=1.0cm,minimum height=1.9cm] (txp) at (2.6,-3.6) {Tx-P};
  \draw[-{Latex[length=3pt]}] ($(mem.south)+(-0.75,0)$) -- (sd.north);
  \draw[-{Latex[length=3pt]}] (mem.west) -- ++(-0.12,0) |- (sp.west);
  \draw[-{Latex[length=3pt]}] (sd) -- (txd);
  \draw[-{Latex[length=3pt]}] (sp) -- (txp);
  \node[align=center,font=\tiny] at (1.65,-5.0) {each engine reads the model\\ once per pass, at its own\\ pace and with its own slack};
  \def\yD{-1.0}
  \draw[fib] (txd.east) -- (12.3,\yD);
  \node[anchor=south west] at (3.7,\yD+0.22) {\textbf{Decode trunk (fast)}: one stream on all 16\,$\lambda$/core $=$ 3.2\,TB/s per accelerator};
  \foreach \x in {4.3,5.0,5.7,7.6,8.3,9.0,10.9,11.6} {
    \node[tap] at (\x,\yD) {};
    \draw[drop] (\x,\yD-0.15) -- (\x,\yD-0.55);
    \node[pod,minimum width=0.5cm] at (\x,\yD-0.7) {pod};
  }
  \node[amp] at (6.65,\yD) {};
  \node[amp] at (9.95,\yD) {};
  \node[dots] at (12.6,\yD) {$\cdots$};
  \node[anchor=west,lbl] at (3.7,\yD-1.15) {decode pods: 25 chassis each; receivers enable all 16\,$\lambda$/core};
  \node[draw,dashed,fill=gray!8,minimum width=8.6cm,minimum height=0.45cm] (net) at (8.0,-2.85) {RDMA network (KV hand-off, CP ring)};
  \draw[{Latex[length=3pt]}-{Latex[length=3pt]},black!60] (11.6,-1.85) -- (11.6,-2.62);
  \draw[{Latex[length=3pt]}-{Latex[length=3pt]},black!60] (11.6,-3.08) -- (11.6,-3.9);
  \def\yP{-4.75}
  \draw[fib] (txp.east) -- (3.35,-3.6) -- (3.35,\yP) -- (12.3,\yP);
  \node[anchor=west,lbl] at (3.7,\yP+1.15) {prefill pods: each chassis enables its subline's $\lambda$; P1--P8 interleave on the same pods};
  \foreach \x in {4.3,5.0,5.7,7.6,8.3,9.0,10.9,11.6} {
    \node[tap] at (\x,\yP) {};
    \draw[drop] (\x,\yP+0.15) -- (\x,\yP+0.55);
    \node[pod,minimum width=0.5cm] at (\x,\yP+0.7) {pod};
  }
  \node[amp] at (6.65,\yP) {};
  \node[amp] at (9.95,\yP) {};
  \node[dots] at (12.6,\yP) {$\cdots$};
  \node[anchor=north west] at (3.7,\yP-0.22) {\textbf{Prefill trunk (slow)}: sublines P1--P8 on disjoint $\lambda$; at $k = 16$ one $\lambda$/core each $=$ 0.2\,TB/s per accelerator};
  \node[anchor=west,lbl,align=left] at (12.85,\yP) {more prefill trunks\\ when $k < 8$};
  \begin{scope}[xshift=13.5cm,yshift=0.95cm]
    \draw[dashed,black!60] (0,0) rectangle (4.3,-3.5);
    \node[anchor=north west,font=\scriptsize\bfseries] at (0.05,-0.05) {Inside a pod};
    \node[amp,shape border rotate=270] at (0.4,-0.65) {};
    \node[anchor=west,lbl] at (0.65,-0.65) {pod-entry MC-PDFA};
    \draw[fib] (0.4,-0.85) -- (0.4,-2.55);
    \foreach \y/\t in {-1.1/chassis 1, -1.5/chassis 2, -1.9/{\dots\ chassis 25}} {
      \node[tap] at (0.4,\y) {}; \draw[drop] (0.55,\y) -- (0.95,\y); \node[anchor=west,lbl] at (1.0,\y) {\t}; }
    \node[draw,fill=nodefill,text width=3.9cm,minimum height=0.6cm,align=center,font=\tiny] at (2.15,-2.95) {chassis: 8-cable bundle, cable $i$ $\to$ accelerator $i$;\\ 16 cores $\times$ 16\,$\lambda$ CPO receivers each};
  \end{scope}
\end{tikzpicture}}
\caption{An asymmetric \Line{}. One weights server holds one copy of the model and runs one stream engine per line: a fast decode stream (D) and eight slow prefill sublines (P1--P8). Each trunk has its own transmitter (Tx: a laser bank and $8 \times 16 \times 16 = 2{,}048$ lanes modulated at 100\,Gb/s); a fast stream drives all lanes of its trunk, a slow subline only the lanes of the wavelengths it owns. Each trunk is a tap-and-amplify tree of pods and chassis as in~\cite{obm} (MC-PDFAs: triangles; 96:4 taps: squares). Prefill and decode chassis exchange KV over the RDMA network.}
\label{fig:arch}
\end{figure*}

\paragraph{One server, fast and slow trunks.} \autoref{fig:arch} shows an asymmetric \Line{}. One weights server keeps one copy of the model in HBM and runs one \emph{stream engine} per line: one for the decode line and one for each prefill subline. Each engine walks the model in broadcast order at its own pace, inserts its own per-layer slack, sized for the most loaded unit of its line, and hands the bytes to the transmitter of its trunk. A transmitter has a laser bank that produces the 16 wavelengths and, for each of the 128 cores of the eight-cable bundle, 16 lanes modulated at 100\,Gb/s PAM4: 2,048 lanes in all. A lane always runs at 100\,Gb/s. The decode engine drives all 2,048 lanes of the fast trunk, so each decode accelerator receives 3.2\,TB/s on its cable. A prefill subline owns a subset of the wavelengths of a slow trunk and drives only the lanes of those wavelengths: at $k = 16$, one wavelength on each of the 128 cores, so each of its accelerators receives 0.2\,TB/s. A subline is slow because it has few lanes, not because its lanes are slow, so fast and slow trunks use the same transmitters, amplifiers, fiber and receivers. For MoE models a subline lights more of its own lanes during the expert segment of a pass than during the shared segment (\autoref{sec:moe}). The engines need no coordination with each other: each line runs its own lockstep, and finished prompts reach the decode pool over the RDMA network, not through the server.

\paragraph{Server bandwidth.} Every stream rereads the model once per pass, so the server's mean read rate is the model size times the sum over its streams of one over the stream's pass time, independent of how many accelerators listen to a stream: a subline of 100 chassis costs the server as much as one of 1,000. Because streams pause during attention slack, instantaneous demand peaks when uncoordinated streams transmit concurrently; \autoref{sec:config} gives both the mean and peak figures.

\paragraph{What a slow fiber buys.} Three things, each discussed below. It makes CP's KV exchange small next to attention (\autoref{sec:cp}). It gives the routed experts of MoE models enough tokens to use a much larger share of their compute (\autoref{sec:moe}). And it turns one line into $k$ sublines, so that prompts of similar length can share a subline and its slack (\autoref{sec:cp}).

\paragraph{What it costs.} A pass is $k$ times longer, which raises the floor of TTFT: at $k = 16$, Llama-3.1-405B needs 253\,ms of weight streaming per pass (262\,ms at full batch with exposed TP collectives) even for a short prompt. And by \autoref{eq:sram} the on-chip activations grow $k$-fold, as \autoref{tab:sweep} lists: 8.1\,MB at full rate, 32.5\,MB at $k = 4$, 65\,MB at $k = 8$ and 130\,MB ($124$\,MiB) at $k = 16$. For scale, an H100 SXM5 has 50\,MiB ($52.4$\,MB) of L2 cache and 33\,MiB ($34.6$\,MB) each of registers and combined L1/shared memory, 116\,MiB ($121.6$\,MB) of SRAM in all~\cite{choquette2023hopper}; an MI300X has a 256\,MiB ($268$\,MB) last-level cache~\cite{amd_cdna3}. An activation-stationary accelerator needs this capacity close to its arrays: $k = 4$ ($31$\,MiB) fits in an H100's L2 alone, while $k = 16$ ($124$\,MiB) exceeds all of an H100's SRAM and amounts to nearly half of an MI300X's last-level cache.

\paragraph{How slow.} Since throughput at the knee is free of $k$, the right $k$ is the smallest that does what is needed, because it minimizes both the on-chip capacity and the pass time. Dense models need it only for CP; MoE models need it for their experts. We derive both conditions next; \autoref{tab:sweep} shows the result of every choice.

\section{Chunking or Context Parallelism}
\label{sec:cp}

\begin{figure}[t]
\centering
\begin{tikzpicture}[x=0.46cm,y=0.45cm,font=\scriptsize]
  \node[anchor=west] at (-0.2,4.9) {\textbf{(a) Chunking}};
  \foreach \u in {0,1,2,3} { \node[anchor=east] at (-0.1,3.5-\u) {u\the\numexpr\u+1\relax}; }
  \foreach \p/\c in {0/10,1/30,2/55,3/80} {
    \fill[blue!\c] (\p*1.6,3.1) rectangle ++(1.4,0.8);
    \node at (\p*1.6+0.7,3.5) {A\the\numexpr\p+1\relax};
  }
  \foreach \u in {1,2,3} \foreach \p in {0,1,2,3} { \fill[gray!20] (\p*1.6,3.1-\u) rectangle ++(1.4,0.8); }
  \foreach \p in {0,1,2,3} { \node at (\p*1.6+0.7,-0.75) {p\the\numexpr\p+1\relax}; }
  \begin{scope}[xshift=4.15cm]
  \node[anchor=west] at (-0.2,4.9) {\textbf{(b) CP}};
  \foreach \u in {0,1,2,3} { \fill[blue!45] (0,3.1-\u) rectangle ++(1.4,0.8); \node at (0.7,3.5-\u) {A\the\numexpr\u+1\relax}; }
  \foreach \u in {0,1,2,3} \foreach \p in {1,2,3} { \fill[gray!20] (\p*1.6,3.1-\u) rectangle ++(1.4,0.8); }
  \draw[-{Stealth},thick,red!70!black] (1.5,3.4) to[bend left=50] (1.5,0.6);
  \node[red!70!black,anchor=west,align=left] at (1.55,2.0) {KV\\ring};
  \foreach \p in {0,1,2,3} { \node at (\p*1.6+0.7,-0.75) {p\the\numexpr\p+1\relax}; }
  \end{scope}
\end{tikzpicture}
\caption{A prompt A of four units' worth of tokens on units u1--u4 over passes p1--p4. (a) Chunking keeps it on one unit for four passes; later chunks attend to more tokens (darker) and set the slack of the whole line. (b) CP spreads it over four units in one pass with balanced causal striping; the units exchange KV in a ring. Gray: other prompts.}
\label{fig:chunkcp}
\end{figure}
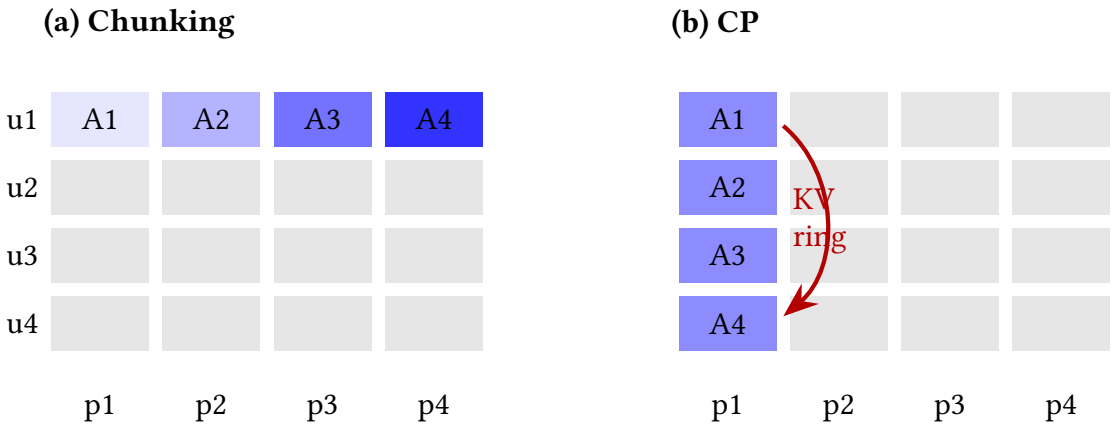

Each unit takes $b$ tokens per pass from a first-in, first-out stream of prompts, so short prompts share a unit and a prompt that does not fit spills over. \autoref{fig:chunkcp} shows the two ways to continue a prompt that spills.

\paragraph{Chunking} It continues the prompt on the same unit in the next pass. Each chunk attends to the prompt's earlier tokens, which the unit holds in its HBM. Chunking needs no communication, and a pass holds whatever mix of prompts and chunks the stream brings. It has two costs. First, a prompt of $C$ tokens takes $\lceil C/b\rceil$ passes; since the pass time grows with $b$, a long prompt takes about the same time at any $k$, close to what one unit needs to compute it alone: 3.5--3.7\,s for 32k tokens on 405B. Second, the units of a line are at different points in their prompts. A unit with the last chunk of a long prompt does attention over the whole prompt, a neighbor with its first chunk over almost nothing. Because the line waits for its slowest unit, the attention slack of a pass is about twice its mean (1.97$\times$ for 405B at $k = 16$), and the linear layers wait on it.

\paragraph{Context parallelism} It spreads the rest of the prompt over the next units in the same pass. With load-balanced causal striping~\cite{liu2024ringattention,brandon2023striped} every unit of the prompt gets the same share of its attention, so units that hold similar prompts carry similar slack, and the slack of a pass falls to 1.14$\times$ its mean on 405B. The prompt finishes in one pass. The price is communication: each unit must see the KV of the other shards, which travels in a ring while attention runs. For a shard of $x$ tokens of a $C$-token prompt across $m = C/x$ units, attention takes $2 L d_q x C/(G P_{\mathrm{attn}})$ and the ring $\frac{m-1}{m} C\, s_{kv}/B_{\mathrm{link}} < C\, s_{kv}/B_{\mathrm{link}}$, where $G$ is the accelerators per unit, $s_{kv}$ the KV bytes per token and $B_{\mathrm{link}}$ the unit's link bandwidth. The exact crossover is $x \ge (1 - 1/m)\,x^*$; a sufficient condition, tight for large rings, is
\begin{equation}
x \;\ge\; x^* \;=\; \frac{G\, P_{\mathrm{attn}}\, s_{kv}}{2 L\, d_q\, B_{\mathrm{link}}} ,
\label{eq:ring}
\end{equation}
independent of the prompt length. For 405B, a chassis with eight 50\,GB/s NICs, $x^* = 1{,}979$ tokens: at full rate ($x \le 248$) the ring takes eight times longer than attention, and $k = 8$ is where it breaks even. Since a unit that holds parts of two prompts receives both prompts' KV, we use $k = 16$. For Maverick, whose units are single accelerators connected by 400\,GB/s NVLink inside a chassis, $x^* = 792$; a prompt leaves the eight-accelerator chassis once it exceeds $8b$, so keeping prompts up to 31.7k tokens ($8 \times 3{,}966$, 99.99\% of ShareChat turns) inside a chassis again means $k = 16$. A 32,000-token prompt needs a ninth accelerator on another chassis: alone, its own pass would take about 0.22\,s, its ring crossing chassis over RDMA, against 0.19\,s for 31,728 tokens within one chassis; on a loaded line both finish with their subline's pass, 0.34\,s (\autoref{tab:main}). V4-Pro's FP8 compressed KV (6\,KB per token beyond its 128-token local window) makes its ring negligible at any $k$.

\paragraph{When to use which.} We pack whole prompts and use CP only for prompts that spill over a unit, so CP is used only when it has to be. With a slow fiber, CP is better on all three models in both throughput and TTFT (\autoref{tab:main}); chunking remains the choice when inter-unit bandwidth is scarce, as at full fiber rate.

\paragraph{Sublines.} Attention per token grows with prompt length, so a subline that mixes short and long prompts has uneven units whichever policy it uses. We give each subline one length bucket, chosen so that every bucket holds the same share of prompt tokens, and size the sublines in proportion to their pass times so that all buckets keep up. A trunk carries $k_{\mathrm{trunk}}$ sublines, where $k_{\mathrm{trunk}} = k$ for dense models and $\min(k_{\mathrm{sh}}, k_{\mathrm{ex}})$ for MoE models (\autoref{sec:moe}), so $S$ sublines need $\lceil S/k_{\mathrm{trunk}} \rceil$ trunks, each with its own lasers and amplifiers, and the weights server reads the model $S$ times per pass. With $S = 8$, 405B at $k = 16$ needs one trunk and a mean of 11\,TB/s of server reads, less than its decode line (17\,TB/s); Maverick needs four trunks and 19\,TB/s; V4-Pro at $k_{\mathrm{sh}} = 2$ needs eight trunks and 120\,TB/s, about six times its decode line (\autoref{sec:config} also gives the peaks). The slower V4-Pro configurations of \autoref{tab:sweep} reach the same throughput with fewer trunks and less server bandwidth, at the price of more on-chip capacity and longer passes.

\paragraph{KV hand-off.} A finished prompt's KV moves to a decode accelerator over RDMA layer by layer, while later layers are still being computed, so only the last layer's transfer is exposed. At the throughputs of \autoref{tab:main} this traffic is 0.8, 4.6 and 0.06\,GB/s per accelerator for 405B, Maverick and V4-Pro, under a tenth of a 50\,GB/s NIC.

\section{Mixture of Experts}
\label{sec:moe}

Under DP-attention + EP, each accelerator holds $b$ tokens for the shared weights, and the routed experts on its port see the tokens that the eight accelerators of the chassis send them: on average $8\,b\,k_{\mathrm{top}}/E$ per expert for $E$ experts and top-$k_{\mathrm{top}}$ routing. That is $b/16$ for Maverick and $b/8$ for V4-Pro. In the symmetric \Line{} both segments stream at 3.2\,TB/s, the shared segment caps $b$ at 248, and an expert receives 16 to 31 tokens while its jitter-margined batch limit is 248 (or 129 for V4-Pro's MXFP4 experts with $s_w = 0.52$; knees $\lfloor b^*\rfloor = 262$ and $136$). The experts stream most of the bytes and do little with them, and throughput falls to 0.35$\times$ (Maverick) and 0.56$\times$ (V4-Pro) of the baseline.

We therefore stream the two segments at different rates: the shared weights at $B_a/k_{\mathrm{sh}}$ and the experts at $B_a/k_{\mathrm{ex}}$, by changing how many wavelengths a stream occupies between segments. The shared segment sets $b \approx 248\,k_{\mathrm{sh}}$ ($3{,}966$ at $k_{\mathrm{sh}} = 16$); the expert segment must keep up with its most loaded expert. If the busiest expert of a pass sees $\sigma$ times the mean, the expert segment keeps up when $\sigma \cdot 8 b k_{\mathrm{top}}/E \le s_w \cdot (b/k_{\mathrm{sh}})\, k_{\mathrm{ex}}$, that is
\begin{equation}
\frac{k_{\mathrm{sh}}}{k_{\mathrm{ex}}} \;\le\; \frac{s_w\, E}{8\,\sigma\, k_{\mathrm{top}}} .
\label{eq:moe}
\end{equation}
A push stream cannot let the hottest expert lag, so $\sigma$ is a hard margin rather than an average; we use $\sigma = 1.8$. The bound is 8.9 for Maverick and 2.3 for V4-Pro, so we use $k_{\mathrm{sh}}/k_{\mathrm{ex}} = 8$ and 2. A larger ratio would make the busiest expert miss the stream; with the ratio at its bound, raising both slow-down factors together no longer changes throughput: for V4-Pro, $k_{\mathrm{sh}} = 2$ with experts at full rate already gives all of it (\autoref{tab:sweep}). Maverick takes $k_{\mathrm{sh}} = 16$, $k_{\mathrm{ex}} = 2$ because CP needs the larger units. Separate pacing does not bring the average expert to its knee: at the selected rates the mean expert receives 248 of its 496 tokens on Maverick and 62 of 129 on V4-Pro, about half, while the busiest modeled expert ($\sigma = 1.8$) uses about 90\%. What it does is raise expert utilization several-fold while leaving room for the busiest expert.

Even so, Maverick remains at 0.71$\times$ the baseline. The loss comes in roughly equal parts from three places: the shared segment includes bytes that prefill barely computes on (embeddings and the output head), the expert segment is sized for the hottest expert, and Maverick's attention is large next to its 17\,B active parameters, so lockstep slack weighs more. The last part is an upper bound: we charge full attention in all of Maverick's layers, although three in four use chunked attention over 8,192 tokens, which would reduce the slack of prompts longer than that. The baseline suffers neither of the first two, and we give it no expert imbalance at all.

\section{Optimizations}
\label{sec:opt}

The results of \autoref{sec:eval} use only the mechanisms above. This section describes two optimizations: piggybacking, which we evaluate separately in \autoref{sec:e2e}, and moving accelerators between pools at run time, which we describe but do not evaluate.

\paragraph{Piggybacking on the decode line.} A decode unit at less than full load has free token slots: it could apply each weight to more tokens than it has requests. A short prompt can use them. It runs in one decode step on the decode unit that will serve it, its attention adds to that step's slack, and its KV does not move. Two limits apply: the prompt's tokens must fit in the free slots, and the extra attention, spread over the line's units, must stay within a slack budget, which we set to 10\% of the step time. Prompts that wait longer than two decode steps fall back to the prefill pool.

Piggybacking matters most with prefix caching. In a multi-turn chat, the KV of the conversation so far already sits with the decode accelerator that produced the previous reply. Prefilling the new message there needs only the new tokens; prefilling it in a separate pool needs the cached KV moved there first. This assumes that the conversation's KV stays resident on its decode unit between turns, which takes HBM capacity that we do not charge; if it is evicted to a KV store, piggybacking must reload it and saves only the latency. In ShareChat, that is 24\,MB per new token for 405B and 9.2\,MB for Maverick (\autoref{sec:eval}).

\paragraph{Moving accelerators between pools.} In the configuration we evaluate (\autoref{sec:config}), an accelerator's role is fixed by cabling: its chassis hangs on the decode trunk or on a prefill trunk. The right split, however, depends strongly on the workload. Without prefix caching, the end-to-end evaluation puts 57--58\% of 405B's accelerators in the prefill pool; with prefix caching, 2--3\% (\autoref{tab:e2e}). A fixed split sized for one mix wastes capacity under the other, and real traffic moves between such mixes over the day.

Roles can be changed at run time, because nothing in an \Line{} accelerator fixes its role. All accelerators have the same HBM, so any of them can hold decode KV, and all have receivers for all 16 wavelengths of every core, which decode needs. The role is set by two things outside the accelerator: which trunk's light reaches its pod, and which wavelengths its receivers enable.
\begin{itemize}
\item \emph{Between prefill sublines,} no hardware is needed. A chassis moves to another subline on the same trunk by enabling that subline's wavelengths at a pass boundary of both sublines.
\item \emph{Between prefill and decode,} every trunk must pass every pod, and an optical selector at each pod entry, before the pod's MC-PDFA, connects the pod bus to one trunk. Optical circuit switches of the kind deployed in datacenter machine-learning systems~\cite{jouppi2023tpuv4} switch in milliseconds, are transparent to wavelength and data rate, and add a few dB of loss that the pod-entry amplifier absorbs; the same selector therefore serves fast and slow trunks. A multi-core bundle needs either 128 per-core switches per pod behind a fan-out, or a switch for whole multi-core fibers.
\end{itemize}

A role change proceeds in four steps. The scheduler stops admitting work to the pod. A prefill pod finishes its prompts within one or a few passes, under a second. A decode pod either lets its requests finish, which takes tens of seconds (a mean of 1,061 tokens at 24--41\,ms each), or moves their KV to other decode chassis over RDMA, which takes about 1.5\,s for 405B's 77\,GB per accelerator at 50\,GB/s. Then the selector switches, the receivers enable the wavelengths of the new line, and the stream engines of both lines update their membership, which changes whose load sets each line's slack. A role change thus takes seconds, which is fast enough to follow load shifts on the scale of minutes; a pod is 200 accelerators, 0.25\% of the cluster.

The cost is in the network. Every trunk must reach all 400 pods, so each trunk's main line grows to the full length, with its own taps and about 26 main-line amplifiers (the pod-entry amplifiers are shared after the selectors), and every pod needs a selector with one input per trunk. At 25\,W per repeater site~\cite{obm}, the extra amplifiers add 0.65\,kW per trunk (5.2\,kW if budgeted per 16-core cable); the fiber, fan-outs and switch ports are the real cost. Light that a trunk taps off at a pod that currently selects another trunk is wasted, but each trunk's power budget already assumes that it feeds every pod. Piggybacking (above) is a finer-grained alternative that needs no switch: it lets decode accelerators do short prefill work token by token. We do not evaluate dynamic roles in this paper.

\section{Evaluation}
\label{sec:eval}

\subsection{Methodology}

\paragraph{Parameters.} We use the parameters of Atmer et al.~\cite{obm} throughout: $P = 1{,}979$\,TOPS dense FP8 at $\eta = 0.85$; 3.2\,TB/s of fiber per accelerator; H100-class HBM at 3.35\,TB/s, 128\,GB in the baseline; NVLink at 400\,GB/s with 8\,$\mu$s per collective and $1/16$ of collective time exposed; static power of 150\,W per accelerator plus 0.2\,W/GB of HBM refresh, 44.4\,W of NVLink and 4\,W of receiver bias for \Line{}; 25\,W per amplifier site and a 4.1\,kW laser bank per trunk; and dynamic energies of 0.35\,pJ/op, 40\,pJ/B for HBM, 5.6\,pJ/B for fiber reception, 20\,pJ/B for NVLink and 5\,pJ/bit for the weights server. Prefill adds FlashAttention at 80\% of the BF16 peak (792\,TFLOPS) and RDMA at 50\,GB/s and 25\,pJ/B per accelerator, for CP across chassis and for the KV hand-off. \Line{} accelerators keep the HBM that the baseline has left after its weight shard (77.4, 78.0 and 22.5\,GB), as in~\cite{obm}. For Maverick, 78\,GB is what its TP\,+\,EP decode baseline has left; it is more than the 64\,GB that the DP-attention\,+\,EP prefill baseline (below) has left, so \Line{}'s decode holds the same KV as the decode baseline, and every \Line{} accelerator can serve either pool. Both systems use the same accelerator and the same HBM. An H200-class baseline with 4.8\,TB/s of HBM3e would prefill no faster, because its prefill is compute-bound, but it would decode faster, which matters for the decode-bound end-to-end results of \autoref{sec:e2e} and not for \autoref{tab:main}.

\paragraph{Models.} Llama-3.1-405B~\cite{llama3}, Llama-4-Maverick~\cite{maverick} and DeepSeek-V4-Pro~\cite{deepseekv4}, as in~\cite{obm}. V4-Pro's attention combines compressed (CSA) and heavily compressed (HCA) MLA layers with a 128-token window and FP8 compressed KV (405B and Maverick use BF16 KV); without its key and value up-projections in memory, \Line{} runs it in absorbed form, at an effective $d_q = 69{,}632$ per query: the average of the score width with the 64-dimensional decoupled RoPE (73,728) and the value width (65,536), just as the baseline's $d_q = 20{,}480$ averages 24,576 and 16,384. That is 3.4 times the baseline's attention FLOPs. FlashAttention stages the absorbed queries and outputs through local HBM during the slack, and streaming $W^{UV}$ head by head restores the 16,384-wide input to $W^O$ on chip. Writing and reading the 73,728-wide queries and 65,536-wide outputs once per layer in FP8 is 17\,MB per token; we charge it as HBM time in the slack (2.5\,ms per pass at $k_{\mathrm{sh}} = 2$) and as energy (0.68\,mJ per token) (keeping the full absorbed tensor on chip without HBM staging would take 33--73\,MB at V4-Pro's $k_{\mathrm{sh}} = 2$: 65,536 to 73,728 FP8 values per token, single- or double-buffered). We count Maverick's attention as full attention in all layers, which overstates its attention for prompts longer than 8,192 tokens.

\paragraph{Systems.} The baseline stores weights in HBM and runs chunked prefill~\cite{agrawal2024sarathi} with a chunk budget of 8,192 tokens per chassis (32,768 for Maverick, 4,096 per accelerator): TP for 405B, TP + EP for V4-Pro, and DP-attention + EP for Maverick, whose 64\,GB per accelerator of shared and expert weights fit in HBM and avoid TP's all-reduces, which would otherwise bound it. Baseline CP splits prompts longer than a chunk over chassis. \Line{} is either symmetric (3.2\,TB/s, as in~\cite{obm}) or asymmetric: $k = 16$ for 405B, 0.2/1.6\,TB/s (shared/experts) for Maverick and 1.6/3.2\,TB/s for V4-Pro. Each \Line{} configuration has eight length-bucketed sublines on $\lceil 8/k_{\mathrm{trunk}}\rceil$ trunks (\autoref{sec:config}).

\paragraph{Workload.} ShareChat~\cite{sharechat}: 496,822 turns with at most 32,000 tokens of prompt and response, a mean prompt of 5,032 tokens (median 1,844) and a mean response of 1,061. The prompt of a turn holds the whole conversation so far, so this is chat without prefix caching; it stands for workloads with long fresh prompts. \autoref{sec:cache} adds prefix caching.

\paragraph{Model.} Throughput comes from an analytical pass model with a token-level packing simulation. For each subline we draw prompts from its bucket, pack them first-in, first-out into units of $b$ tokens, apply the chunking or CP rule, and compute every unit's attention and ring time per pass; a pass lasts the stream time plus the slack of the slowest unit on the subline (all units of a subline, e.g. 1,250 chassis of 405B). The baseline has no lockstep beyond a chassis (or, under DP-attention, beyond the eight accelerators of an EP group). TTFT is that of an isolated prompt at full load, from its first pass to its first token, without queueing.

\subsection{Cluster configuration}
\label{sec:config}

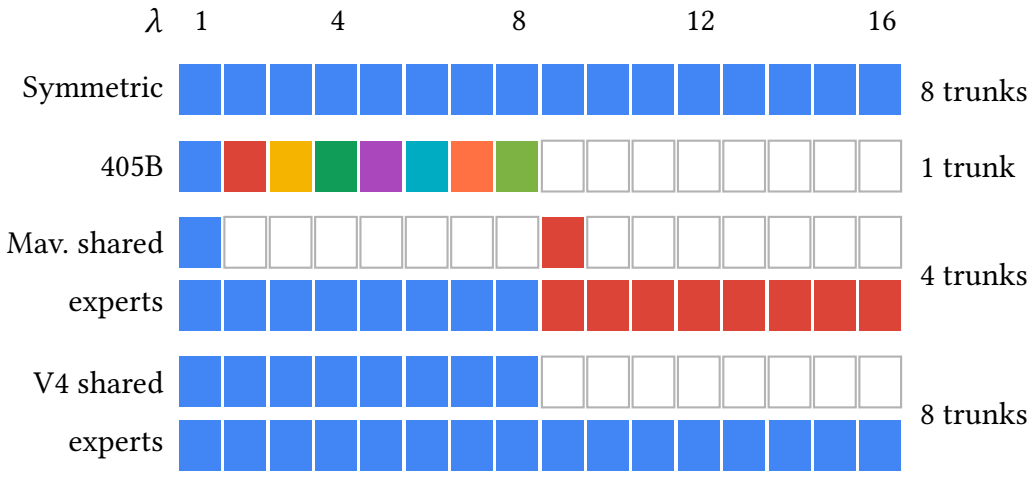
\begin{figure}[t]
\centering
\begin{tikzpicture}[x=0.3cm,y=0.42cm,font=\scriptsize]
  \definecolor{s1}{RGB}{66,133,244}\definecolor{s2}{RGB}{219,68,55}\definecolor{s3}{RGB}{244,180,0}\definecolor{s4}{RGB}{15,157,88}
  \definecolor{s5}{RGB}{171,71,188}\definecolor{s6}{RGB}{0,172,193}\definecolor{s7}{RGB}{255,112,67}\definecolor{s8}{RGB}{124,179,66}
  \foreach \l in {1,4,8,12,16} { \node at (\l-0.5,0.7) {\l}; }
  \node[anchor=east] at (-0.2,0.7) {$\lambda$};
  \newcommand{\cell}[3]{\fill[#3] (#1-1,#2) rectangle ++(0.92,-0.8);}
  \newcommand{\dark}[2]{\draw[gray!60] (#1-1,#2) rectangle ++(0.92,-0.8);}
  \node[anchor=east,align=right] at (-0.2,-0.4) {Symmetric};
  \foreach \l in {1,...,16} { \cell{\l}{0}{s1} }
  \node[anchor=west] at (16.2,-0.4) {8 trunks};
  \node[anchor=east,align=right] at (-0.2,-1.6) {405B};
  \foreach \l/\c in {1/s1,2/s2,3/s3,4/s4,5/s5,6/s6,7/s7,8/s8} { \cell{\l}{-1.2}{\c} }
  \foreach \l in {9,...,16} { \dark{\l}{-1.2} }
  \node[anchor=west] at (16.2,-1.6) {1 trunk};
  \node[anchor=east,align=right] at (-0.2,-2.8) {Mav.\ shared};
  \cell{1}{-2.4}{s1} \foreach \l in {2,...,8} { \dark{\l}{-2.4} } \cell{9}{-2.4}{s2} \foreach \l in {10,...,16} { \dark{\l}{-2.4} }
  \node[anchor=east,align=right] at (-0.2,-3.8) {experts};
  \foreach \l in {1,...,8} { \cell{\l}{-3.4}{s1} } \foreach \l in {9,...,16} { \cell{\l}{-3.4}{s2} }
  \node[anchor=west] at (16.2,-3.3) {4 trunks};
  \node[anchor=east,align=right] at (-0.2,-5.0) {V4 shared};
  \foreach \l in {1,...,8} { \cell{\l}{-4.6}{s1} } \foreach \l in {9,...,16} { \dark{\l}{-4.6} }
  \node[anchor=east,align=right] at (-0.2,-6.0) {experts};
  \foreach \l in {1,...,16} { \cell{\l}{-5.6}{s1} }
  \node[anchor=west] at (16.2,-5.5) {8 trunks};
\end{tikzpicture}
\caption{Wavelength plan of one trunk, per core (the same on all 16 cores of every cable), for the symmetric \Line{} and for the asymmetric \Line{} of 405B ($k = 16$), Maverick (0.2/1.6\,TB/s) and V4-Pro (1.6/3.2\,TB/s). Colors are sublines; white wavelengths are dark; right: trunks in the prefill pool. MoE sublines light more of their own wavelengths during the expert segment of each pass.}
\label{fig:lambda}
\end{figure}

This section lists how the accelerators, pools, trunks and optics are set up in the evaluation; \autoref{tab:config} and \autoref{fig:lambda} summarize it.

\paragraph{Accelerators and pools.} The cluster has 80,000 accelerators in 10,000 chassis of eight, grouped into 400 pods of 25 chassis, as in~\cite{obm}. \autoref{sec:eval}'s tables (\autoref{tab:main}, \autoref{tab:sweep} and \autoref{tab:cache}) evaluate prefill alone and use all 80,000 accelerators as the prefill pool, just as Atmer et al.~\cite{obm} evaluate decode alone on all 80,000; this normalizes prefill throughput, power and energy to the same cluster. The end-to-end evaluation of \autoref{sec:e2e} splits the same 80,000 accelerators between a prefill pool and a decode pool (\autoref{sec:e2e-config}).

\paragraph{Receivers.} Every accelerator has one port: a 16-core cable with 16 wavelengths per core. An accelerator of a subline slowed by $k$ enables $16/k$ wavelength receivers on each of its 16 cores, the wavelengths that carry its subline, and leaves the others dark. At $k = 16$ that is one wavelength per core, $16 \times 100$\,Gb/s $= 0.2$\,TB/s. Under TP (405B), the eight cables of a chassis carry the eight slices of every layer, so the eight accelerators of a chassis belong to the same subline and enable the same wavelengths. Under DP-attention + EP (the MoE models), cable $i$ carries the shared weights and the $i$-th eighth of the routed experts; the eight accelerators of a chassis still share a subline because their experts exchange tokens every MoE layer. We bill every accelerator the full 4\,W of receiver bias of~\cite{obm}, although dark receivers could be power-gated.

\paragraph{Wavelength plans.} \autoref{fig:lambda} shows how one trunk's 16 wavelengths per core are shared. A subline owns a fixed set of wavelengths; a trunk carries as many sublines as its 16 wavelengths allow.
\begin{itemize}
\item \emph{Symmetric (3.2\,TB/s).} A subline owns all 16 wavelengths, so each of the eight sublines needs its own trunk.
\item \emph{405B at $k = 16$.} Each subline owns one wavelength per core. One trunk carries all eight sublines on wavelengths 1--8; wavelengths 9--16 stay dark and could carry eight more sublines.
\item \emph{Maverick at 0.2/1.6\,TB/s.} Each subline owns eight wavelengths per core, the number its expert segment needs. During the shared segment it lights one of them (0.2\,TB/s), during the expert segment all eight (1.6\,TB/s). A trunk carries two sublines; the pool needs four trunks.
\item \emph{V4-Pro at 1.6/3.2\,TB/s.} Each subline owns all 16 wavelengths and lights eight of them during the shared segment. A trunk carries one subline; the pool needs eight trunks.
\end{itemize}
Switching between segments changes only which of a subline's own wavelengths are lit and which receivers are enabled; no wavelength is shared between sublines, so sublines on a trunk never need to be coordinated.

\paragraph{Trunks and amplification.} A trunk is one tap-and-amplify tree as in~\cite{obm}: a main line that taps pods, each pod a bus that taps its chassis. One MC-PDFA site sits at each pod entry and one between consecutive main-line spans of 15 pods, which gives the 426 sites of~\cite{obm} for 400 pods. Each trunk has its own laser bank (4.1\,kW) and its own amplifiers (25\,W per site, as in~\cite{obm}). When the prefill pool needs $T = \lceil 8/k_{\mathrm{trunk}} \rceil$ trunks, each trunk feeds about $1/T$ of the pool's chassis, and the sublines that share a trunk interleave their chassis on the same pods; an accelerator's subline is set by the wavelengths it enables. The amplifier count therefore stays close to 426 for any $T$ (424 for four or eight trunks), and the optics' static power grows only with the laser banks, from 14.8\,kW (one trunk) to 43.4\,kW (eight trunks), against 30--60\,MW for the cluster (budgeting 25\,W per 16-core cable rather than per eight-cable site raises optics power to 89--118\,kW, still under 0.4\% of cluster power). The 25\,W per site of~\cite{obm} assumes an efficient multi-core amplifier. A commercial single-core O-band fluoride PDFA delivers 18\,dBm for up to 30\,W, about 0.2\% wall-plug efficiency~\cite{Takada2023}; at that efficiency, the 5.1\,W of optical power per eight-cable site ($+4$\,dBm on each of the 256 channels of a cable) would take about 2.4\,kW per site and about 1\,MW for the pool's 424--426 sites. That is 1.7--3.5\% of cluster power and about 8\,mJ per token on 405B, which would raise its energy ratio from 1.01$\times$ to 1.03$\times$: still small, but not negligible.

\paragraph{Sublines.} The prefill pool has eight sublines, one per length bucket. The buckets hold equal shares of ShareChat's prompt tokens; their boundaries are 4,079, 7,350, 10,596, 14,071, 17,760, 21,684 and 25,960 tokens. Each subline gets a share of the pool in proportion to its pass time, so that all buckets keep up; \autoref{tab:config} lists the resulting range of subline sizes. All accelerators of a subline run in lockstep and wait for the slowest of them; sublines are independent of each other, also when they share a trunk.

\paragraph{Weights server.} The server sends each subline its own stream. The eight cables of a subline each carry one slice of the model, so a subline reads the model once per pass (for MoE models, the shared weights are read once per pass and replicated on chip across the eight cables). With eight sublines, the mean read bandwidth is therefore eight model sizes per pass time (\autoref{tab:config}). For the symmetric \Line{} with eight sublines this is 128--151\,TB/s; the asymmetric configurations of 405B and Maverick average 11 and 19\,TB/s, while V4-Pro at 1.6/3.2\,TB/s averages 120\,TB/s. When the same server also drives the decode line of \autoref{sec:e2e}, it adds 11, 10 and 20\,TB/s, for mean totals of 22, 29 and 140\,TB/s (which set dynamic read energy). Because uncoordinated streams pause during attention slack and burst at line rate during weight segments, worst-case simultaneous streaming across decode and all eight prefill sublines peaks at 38.4, 128 and 230.4\,TB/s. Striped over HBM3e stacks of 1.2\,TB/s each~\cite{micron:hbm3e}, provisioning the full uncoordinated peak takes 32, 107 and 192 stacks (holding 4--13\,GB of the model each, under 0.06\% of the cluster's HBM stacks), while per-stream elasticity buffering across slack or staggering expert segments lowers the requirement toward the 19, 25 and 117 stacks of the mean rate: either way, bandwidth, not capacity, sizes the server. A slower V4-Pro configuration (\autoref{tab:sweep}) or a second server for the prefill lines reduces both figures further.

\begin{table*}[t]
\caption{Optical configuration of the prefill pool (80,000 accelerators, eight sublines). Rate in TB/s per accelerator (MoE: shared/experts) and the policy of \autoref{tab:main}; $\lambda$/core: wavelengths an accelerator enables per core; Sub./trunk: sublines per trunk; Subline size in accelerators; Lasers: laser banks; Optics: laser and amplifier power; Server: mean weights-server read bandwidth.}
\label{tab:config}
\centering
\footnotesize
\setlength{\tabcolsep}{6pt}
\begin{tabular}{@{}llrrrrrrrr@{}}
\toprule
 & & $\lambda$/ & Sub./ & & Subline & MC- & & Optics & Server \\
Model & Rate, policy & core & trunk & Trunks & size & PDFAs & Lasers & (kW) & (TB/s) \\
\midrule
\multirow{2}{*}{405B} & Sym. 3.2, chunk & 16 & 1 & 8 & 8,160--12,180 & 424 & 8 & 43.4 & 149 \\
 & Asym. 0.2, CP & 1 & 8 & 1 & 8,930--11,280 & 426 & 1 & 14.8 & 11 \\
\midrule
\multirow{2}{*}{Maverick} & Sym. 3.2, chunk & 16 & 1 & 8 & 8,460--11,840 & 424 & 8 & 43.4 & 128 \\
 & Asym. 0.2/1.6, CP & 1/8 & 2 & 4 & 7,060--20,050 & 424 & 4 & 27.0 & 19 \\
\midrule
\multirow{2}{*}{V4-Pro} & Sym. 3.2, chunk & 16 & 1 & 8 & 9,830--10,200 & 424 & 8 & 43.4 & 151 \\
 & Asym. 1.6/3.2, CP & 8/16 & 1 & 8 & 9,720--10,410 & 424 & 8 & 43.4 & 120 \\
\bottomrule
\end{tabular}
\end{table*}

\subsection{Results}

\begin{table*}[t]
\caption{Prefill on 80,000 accelerators. Tokens are per 8-accelerator chassis and pass (\Line{}) or step (baseline). TTFT is for an isolated prompt of 5,032 tokens (ShareChat's mean) and of 32,000 tokens, without queueing. Power is total cluster power, static plus dynamic. Energy is per prompt token. Ratios are relative to the baseline with the same policy. Weight DRAM is the memory that holds the weights cluster-wide; HBM saved is relative to the baseline's 10.24\,PB, with \Line{} keeping the HBM the baseline has left after its weights. \Line{} rows give the fiber rate per accelerator in TB/s (MoE: shared/experts). Baselines: TP (405B), DP-attention\,+\,EP (Maverick), TP\,+\,EP (V4-Pro).}
\label{tab:main}
\centering
\footnotesize
\setlength{\tabcolsep}{2.0pt}
\begin{tabular}{@{}cll rrrrrrrrrrrll@{}}
\toprule
 & & & Tokens/ & Pass & \multicolumn{2}{c}{TTFT (s)} & Thr. & Power & \multicolumn{3}{c}{Energy (mJ/token)} & \multicolumn{2}{c}{vs.\ Baseline} & Weight & HBM saved \\
\cmidrule(lr){6-7}\cmidrule(lr){10-12}\cmidrule(lr){13-14}
Model & System & Policy & chassis & (ms) & 5k & 32k & (M tok/s) & (MW) & Static & Dyn. & Total & Thr. & Energy & DRAM & (PB) \\
\midrule
\multirow{6}{*}{\rotatebox{90}{\parbox{1.7cm}{\centering Llama3.1-\\405B}}} & Baseline & chunk & 8,192 & 590 & 0.33 & 2.67 & 139 & 60.9 & 127 & 312 & 438 & --- & --- & 4.05\,PB & --- \\
 & Baseline & CP & 8,192 & 590 & 0.33 & 0.68 & 139 & 60.9 & 127 & 312 & 438 & --- & --- & 4.05\,PB & --- \\
 & Sym. OBM 3.2 & chunk & 248 & 22 & 0.39 & 3.45 & 114 & 53.6 & 150 & 319 & 470 & 0.82$\times$ & 1.07$\times$ & 0.41\,TB & 4.05 (40\%) \\
 & Sym. OBM 3.2 & CP & 248 & 57 & 0.03 & 0.09 & 43 & 31.0 & 397 & 320 & 716 & 0.31$\times$ & 1.63$\times$ & 0.41\,TB & 4.05 (40\%) \\
 & Asym. OBM 0.2 & chunk & 3,966 & 337 & 0.58 & 3.71 & 118 & 53.7 & 145 & 310 & 456 & 0.85$\times$ & 1.04$\times$ & 0.41\,TB & 4.05 (40\%) \\
 & Asym. OBM 0.2 & CP & 3,966 & 305 & 0.28 & 0.34 & 130 & 57.4 & 132 & 310 & 442 & 0.94$\times$ & 1.01$\times$ & 0.41\,TB & 4.05 (40\%) \\
\midrule
\multirow{6}{*}{\rotatebox{90}{\parbox{1.7cm}{\centering Llama4-\\Maverick}}} & Baseline & chunk & 32,768 & 143 & 0.12 & 1.29 & 2287 & 52.8 & 8 & 15 & 23 & --- & --- & 5.12\,PB & --- \\
 & Baseline & CP & 32,768 & 124 & 0.09 & 0.17 & 2637 & 58.2 & 7 & 15 & 22 & --- & --- & 5.12\,PB & --- \\
 & Sym. OBM 3.2 & chunk & 1,984 & 25 & 0.47 & 3.87 & 791 & 29.9 & 22 & 16 & 38 & 0.35$\times$ & 1.64$\times$ & 0.40\,TB & 4.00 (39\%) \\
 & Sym. OBM 3.2 & CP & 1,984 & 148 & 0.08 & 0.27 & 134 & 19.3 & 128 & 16 & 144 & 0.05$\times$ & 6.53$\times$ & 0.40\,TB & 4.00 (39\%) \\
 & Asym. OBM 0.2/1.6 & chunk & 31,728 & 182 & 0.27 & 2.31 & 1743 & 42.6 & 10 & 15 & 24 & 0.76$\times$ & 1.06$\times$ & 0.40\,TB & 4.00 (39\%) \\
 & Asym. OBM 0.2/1.6 & CP & 31,728 & 170 & 0.13 & 0.34 & 1862 & 44.3 & 9 & 15 & 24 & 0.71$\times$ & 1.08$\times$ & 0.40\,TB & 4.00 (39\%) \\
\midrule
\multirow{6}{*}{\rotatebox{90}{\parbox{1.7cm}{\centering DeepSeek-\\V4-\\Pro}}} & Baseline & chunk & 8,192 & 103 & 0.06 & 0.41 & 796 & 49.9 & 22 & 41 & 63 & --- & --- & 8.44\,PB & --- \\
 & Baseline & CP & 8,192 & 103 & 0.06 & 0.10 & 796 & 49.9 & 22 & 41 & 63 & --- & --- & 8.44\,PB & --- \\
 & Sym. OBM 3.2 & chunk & 1,984 & 45 & 0.93 & 5.93 & 444 & 34.3 & 37 & 41 & 77 & 0.56$\times$ & 1.23$\times$ & 0.84\,TB & 8.44 (82\%) \\
 & Sym. OBM 3.2 & CP & 1,984 & 46 & 0.04 & 0.05 & 434 & 33.9 & 38 & 41 & 78 & 0.54$\times$ & 1.25$\times$ & 0.84\,TB & 8.44 (82\%) \\
 & Asym. OBM 1.6/3.2 & chunk & 3,968 & 57 & 0.62 & 3.84 & 692 & 43.4 & 24 & 39 & 63 & 0.87$\times$ & 1.00$\times$ & 0.84\,TB & 8.44 (82\%) \\
 & Asym. OBM 1.6/3.2 & CP & 3,968 & 56 & 0.06 & 0.06 & 703 & 43.8 & 23 & 39 & 62 & 0.88$\times$ & 0.99$\times$ & 0.84\,TB & 8.44 (82\%) \\
\bottomrule
\end{tabular}
\end{table*}

\paragraph{Main results.} \autoref{tab:main} gives the results. With CP, the asymmetric \Line{} reaches 0.94$\times$ the baseline's prefill throughput on 405B, 0.71$\times$ on Maverick and 0.88$\times$ on V4-Pro, at 1.01$\times$, 1.08$\times$ and 0.99$\times$ its energy per token, and removes 4.05, 4.00 and 8.44\,PB of HBM. V4-Pro's ratio includes the staging of its absorbed attention through HBM, which costs it about 5\%. It prefills a 32k-token prompt in 0.34, 0.34 and 0.06\,s, against 0.68, 0.17 and 0.10\,s for the baseline with CP and 2.7, 1.3 and 0.4\,s with chunking alone.

\paragraph{The symmetric \Line{}} At 3.2\,TB/s, chunking is the only workable policy, and it gives 0.82$\times$ on 405B: by \autoref{eq:invariance} the linear layers lose nothing to the fiber rate, but 6\% to the jitter margin and exposed collectives; the remaining 12\% is the attention slack of the slowest unit. MoE models lose more (0.35$\times$, 0.56$\times$) because their experts starve. CP on the symmetric \Line{} is communication-bound on 405B (0.31$\times$) and on Maverick (0.05$\times$, where long prompts leave the chassis), but not on V4-Pro, whose ring is small.

\paragraph{Chunking versus CP} With a slow fiber, chunking has 2--9\% less throughput than CP and takes 2.3--3.8\,s for a 32k prompt. Its attention slack is 1.3--2.0$\times$ its mean, against 1.1--1.7$\times$ for CP. CP spends energy on its KV ring, and chunking spends about as much on static power during its longer slack, so their energy per token differs by at most 3\%.

\paragraph{Energy and power.} Energy per token is close to the baseline's because both are dominated by the same arithmetic (0.28\,J per token for 405B's linear layers alone). \Line{} saves HBM reads of weights and HBM refresh, and pays fiber reception, which at 3,966 tokens per chassis and pass is 0.6\,mJ per token (even a 3--4$\times$ higher 100G PAM4 receiver and FEC budget~\cite{Tan2023,Lu2022DSP} than~\cite{obm}'s 5.6\,pJ/B target~\cite{Ahmed2021} would add under 2\,mJ per token, $<0.5\%$). Static energy rises where throughput falls. Cluster power is 12--24\% below the baseline's for the MoE models, mostly because their throughput is lower; for 405B it is 6\% below.

\begin{table}[t]
\caption{Slowing the fiber, \Line{} only. $k$ is the slow-down from 3.2\,TB/s (MoE: shared/experts). $b$ is tokens per unit and pass, $S_{\mathrm{act}}$ the on-chip activation storage it requires (\autoref{eq:sram}), Stream the linear time of a pass (weight streaming plus exposed intra-chassis collectives). Thr.: throughput relative to the baseline with the same policy; TTFT (s) for an isolated 32k-token prompt.}
\label{tab:sweep}
\centering
\scriptsize
\setlength{\tabcolsep}{2.4pt}
\begin{tabular}{@{}llrrr rr rr@{}}
\toprule
 & & & $S_{\mathrm{act}}$ & Stream & \multicolumn{2}{c}{Chunking} & \multicolumn{2}{c}{CP} \\
\cmidrule(lr){6-7}\cmidrule(lr){8-9}
Model & $k$ & $b$ & (MB) & (ms) & Thr. & TTFT & Thr. & TTFT \\
\midrule
\multirow{5}{*}{405B} & 1 & 248 & 8 & 17 & 0.82 & 3.45 & 0.31 & 0.09 \\
 & 2 & 496 & 16 & 33 & 0.82 & 3.43 & 0.48 & 0.11 \\
 & 4 & 991 & 32 & 66 & 0.83 & 3.47 & 0.67 & 0.14 \\
 & 8 & 1,983 & 65 & 131 & 0.84 & 3.55 & 0.83 & 0.21 \\
 & 16 & 3,966 & 130 & 262 & 0.85 & 3.71 & 0.94 & 0.34 \\
\midrule
\multirow{5}{*}{Maverick} & 1 & 248 & 8 & 20 & 0.35 & 3.86 & 0.05 & 0.27 \\
 & 2/1 & 496 & 16 & 25 & 0.49 & 2.88 & 0.10 & 0.27 \\
 & 4/1 & 991 & 32 & 35 & 0.63 & 2.42 & 0.19 & 0.28 \\
 & 8/1 & 1,983 & 65 & 55 & 0.74 & 2.21 & 0.38 & 0.30 \\
 & 16/2 & 3,966 & 130 & 110 & 0.76 & 2.30 & 0.71 & 0.34 \\
\midrule
\multirow{5}{*}{V4-Pro} & 1 & 248 & 8 & 42 & 0.56 & 5.93 & 0.54 & 0.05 \\
 & 2/1 & 496 & 16 & 51 & 0.87 & 3.84 & 0.88 & 0.06 \\
 & 4/2 & 991 & 32 & 103 & 0.87 & 3.90 & 0.89 & 0.11 \\
 & 8/4 & 1,983 & 65 & 205 & 0.87 & 4.01 & 0.89 & 0.23 \\
 & 16/8 & 3,966 & 130 & 410 & 0.87 & 4.24 & 0.89 & 0.46 \\
\bottomrule
\end{tabular}
\end{table}

\paragraph{How slow.} \autoref{tab:sweep} sweeps $k$; $k = 1$ is the symmetric \Line{}. Under chunking, 405B's throughput hardly moves with $k$ (0.82--0.85$\times$), as \autoref{eq:invariance} predicts; CP rises from 0.31$\times$ to 0.94$\times$ as the ring hides (\autoref{eq:ring}). Maverick's throughput rises with $k$ under both policies, because the shared stream sets the batch the experts see; CP needs $k = 16$ to keep prompts up to 31.7k tokens within a chassis. V4-Pro saturates at $k = 2$ (0.87--0.89$\times$), and every further slow-down only lengthens the pass and the TTFT. The on-chip requirement is the same function of $k$ for all three models: a 405B that settles for $k = 8$ needs 65\,MB and gives up 11\% of throughput relative to $k = 16$.

\subsection{Prefix caching}
\label{sec:cache}

ShareChat's prompts carry the whole conversation. With prefix caching, a follow-up turn needs to prefill only its new message: 75\% of turns are follow-ups, the mean new message has 106 tokens (median 25), and 95\% of follow-ups have at most 256. First turns are short too (101 tokens on average). Prefill then shrinks from 4.74 prompt tokens per output token to 0.10.

\begin{table}[t]
\caption{Prefill pool with prefix caching: new-token throughput, the limit set by moving each conversation's cached KV to the prefill unit over 50\,GB/s per accelerator (NIC), energy per new token and pass time.}
\label{tab:cache}
\centering
\scriptsize
\setlength{\tabcolsep}{2pt}
\begin{tabular}{@{}llrrrrr@{}}
\toprule
 & & Thr. & NIC limit & Energy & vs. & Pass \\
Model & System & \multicolumn{2}{c}{(M new tok/s)} & (mJ/tok) & Base & (ms) \\
\midrule
\multirow{2}{*}{405B} & Baseline & 140 & 166 & 438 & 1.00$\times$ & 587 \\
 & Asym. OBM 0.2 & 108 & 166 & 469 & 0.77$\times$ & 366 \\
\midrule
\multirow{2}{*}{Maverick} & Baseline & 436 & 436 & 56 & 1.00$\times$ & 147 \\
 & Asym. OBM 0.2/1.6 & 436 & 436 & 54 & 1.00$\times$ & 215 \\
\midrule
\multirow{2}{*}{V4-Pro} & Baseline & 799 & 14,286 & 63 & 1.00$\times$ & 103 \\
 & Asym. OBM 1.6/3.2 & 680 & 14,286 & 63 & 0.85$\times$ & 58 \\
\bottomrule
\end{tabular}
\end{table}

\autoref{tab:cache} gives the throughput of a prefill pool that receives only new tokens. Each new token now attends to a long cached prefix (4,926 tokens on average), so attention weighs more, and \Line{}'s lockstep costs more: 405B falls to 0.77$\times$ the baseline and V4-Pro to 0.85$\times$. More important is that the prefix KV must reach the prefill unit: 24\,MB per new token for 405B and 9.2\,MB for Maverick. For Maverick this caps both systems at 436\,M new tokens/s, the bandwidth of every NIC in the cluster. A separate prefill pool thus pays heavily in network traffic for cached follow-ups; \autoref{sec:e2e} evaluates prefilling them on the decode line instead.

\section{End-to-End Serving}
\label{sec:e2e}

This section evaluates prefill and decode together, with service-level objectives, because two questions need them: whether chunking's long TTFT matters once queueing is included, and whether piggybacking pays.

\paragraph{Simulation.} We simulate a slice of the cluster (1/10 for 405B, 1/50 for the MoE models) with Poisson arrivals of ShareChat turns. The prefill pool uses the pass times of \autoref{sec:eval}, per length bucket; under chunking a prompt joins the unit with the least queued work, under CP it joins its bucket's queue.

The decode pool uses the decode model of Atmer et al.~\cite{obm} (their Eqs.~4--5) with their configurations. That paper evaluates decode on a workload whose requests hold 1,450 tokens of context on average; ShareChat's requests hold 7,660 (the mean resident context over decode steps), so we cannot take its operating points as they are. We calibrate the model to reproduce its Table~V at 1,450 tokens and evaluate it at 7,660. For each system, the operating point is the smallest number of requests per chassis that gives within 3\% of the peak decode rate and whose KV fits in HBM. For 405B, both systems hold 136 requests per chassis at 36\,ms per step. For Maverick, the baseline holds 360 at 33\,ms and \Line{} 368 at 41\,ms: both are limited by KV capacity, and at that load \Line{}'s step is still set by its weight stream. For V4-Pro, the baseline holds 376 at 35\,ms and \Line{} 1,920 at 43\,ms. The decode ratios at ShareChat's context are therefore 0.99$\times$, 0.84$\times$ and 4.17$\times$, against 0.96$\times$, 0.97$\times$ and 1.57$\times$ in~\cite{obm}. V4-Pro's large ratio comes from the baseline's layout: \cite{obm}'s baseline replicates V4-Pro's single KV head across its TP group, so every accelerator holds the KV of all its chassis's requests, while \Line{}'s DP attention holds an eighth of it. A baseline that shards V4-Pro's decode attention by request would hold more requests and narrow this gap; we keep the baseline of~\cite{obm}. The step time falls linearly to the stream time when the pool is empty. The decode pool starts at its stationary population.

A finished prompt's first token is emitted after its last layer's KV transfer; it then waits for a decode slot. With prefix caching, the cached KV of a follow-up turn must reach the prefill pool before its prefill starts. We model the prefill pool's NICs (50\,GB/s per accelerator) as one first-come, first-served server, so these transfers queue when they exceed the pool's network bandwidth. Piggybacked prompts need no transfer; we assume, as in \autoref{sec:opt}, that the conversation's KV is still on its decode unit, and do not charge the HBM this takes.

The split between pools is chosen to balance their token rates. We report the highest arrival rate at which three 99th percentiles stay within their objectives: TTFT within 1\,s, the time between tokens (TBT) within 50\,ms, and the \emph{first gap}, between a request's first and second tokens, within 100\,ms. The first gap includes the wait for a decode slot and, for piggybacked prompts, the step that runs their prefill. We measure after 50\,s (405B) or 40\,s (MoE) of warm-up, for 100 (80)\,s. The search starts at the balance point; if the objectives hold there, it tries rates up to 3$\times$ higher, and otherwise it bisects below. The baseline uses whichever chunk budget of three (2k--8k tokens per chassis for TP models, 8k--32k for Maverick) sustains the most.

\paragraph{Pools and optics.}
\label{sec:e2e-config}
The prefill pool is configured as in \autoref{sec:config}, scaled to its share $\alpha$ of the accelerators: eight sublines on $\lceil 8/k \rceil$ trunks with the same wavelength plans, each subline sized in proportion to its pass time and to the share of the pool's prompt tokens in its bucket. The decode pool is the symmetric \Line{} of~\cite{obm}: full rate (3.2\,TB/s, all 16 wavelengths), the same split-port layout (TP for 405B, DP-attention + EP for the MoE models), one lockstep line on its own trunk. The two pools are separate trees, so an accelerator belongs to one pool by its cabling (\autoref{sec:opt} describes how roles could change at run time); the split $\alpha$ balances the token rates of the two pools for each system, and \autoref{tab:e2e} gives it with the resulting numbers of prefill and decode accelerators. Without prefix caching, prompts carry 4.74 tokens per output token and the prefill pool takes 16--83\% of the cluster. With CP it holds 45,500 accelerators (baseline) and 46,400 (asymmetric \Line{}) for 405B, leaving 34,500 and 33,600 for decode; 13,000 and 15,000 for Maverick (67,000 and 65,000 for decode); and 31,200 and 60,100 for V4-Pro (48,800 and 19,900 for decode). The symmetric \Line{} lines need the largest prefill pools (28,200 for Maverick, 66,200 for V4-Pro) because their prefill is slowest. The asymmetric \Line{} needs a larger prefill pool than the baseline on Maverick because its prefill is slower (0.71$\times$), and on V4-Pro because its decode is faster (4.17$\times$). With prefix caching the prefill pool shrinks to 700--4,900 accelerators (1--6\%), and with piggybacking it serves only prompts of more than 256 new tokens and those that fall back; the decode pool then holds 75,100--79,300 accelerators. An \Line{} prefill pool of 1,000--4,900 accelerators still has eight sublines and the same trunk count, so its sublines hold about 15--75 chassis each. The baseline's pools hold the same model in HBM; its decode pool uses the baseline configuration of~\cite{obm}.

\begin{table*}[t]
\caption{End-to-end serving of ShareChat on 80,000 accelerators. $\alpha$ is the share of accelerators in the prefill pool, Pre./Dec.\ the resulting prefill and decode accelerators (thousands). Rate: the highest output-token rate (M tok/s, cluster-wide) at which p99 TTFT $\le 1$\,s, p99 TBT $\le 50$\,ms and p99 first gap $\le 100$\,ms; --- if none. vs.\ Base is relative to the baseline with CP. Latencies and the share of piggybacked (PB) requests are measured at 80\% of the rate at which the pools balance; the first gap is the time between a request's first and second tokens.}
\label{tab:e2e}
\centering
\footnotesize
\setlength{\tabcolsep}{5pt}
\begin{tabular}{@{}llrcrrrrrrr@{}}
\toprule
 & & & Pre./Dec. & \multicolumn{2}{c}{At SLO} & \multicolumn{5}{c}{At 80\% load} \\
\cmidrule(lr){5-6}\cmidrule(lr){7-11}
 & & & accel. & Rate & vs. & \multicolumn{2}{c}{TTFT (s)} & TBT p99 & First gap & PB \\
Model & System & $\alpha$ & (k) & (M/s) & Base & p50 & p99 & (ms) & p99 (ms) & (\%) \\
\multicolumn{11}{@{}l}{\emph{Without prefix caching}}\\
\midrule
\multirow{6}{*}{405B} & Baseline, chunk & 0.57 & 45.3 / 34.7 & --- & --- & 0.276 & 2.48 & 30 & 58 & 0 \\
 & Baseline, CP & 0.57 & 45.5 / 34.5 & 15.9 & 1.00$\times$ & 0.208 & 0.38 & 30 & 58 & 0 \\
 & Sym. OBM, chunk & 0.61 & 48.9 / 31.1 & --- & --- & 0.150 & 3.07 & 30 & 58 & 0 \\
 & Asym. OBM, chunk & 0.60 & 48.3 / 31.7 & --- & --- & 0.513 & 3.40 & 30 & 58 & 0 \\
 & Asym. OBM, CP & 0.58 & 46.4 / 33.6 & 15.1 & 0.95$\times$ & 0.426 & 0.66 & 30 & 58 & 0 \\
 & Asym. OBM, CP + PB & 0.58 & 46.1 / 33.9 & 15.1 & 0.95$\times$ & 0.376 & 0.66 & 30 & 57 & 28 \\
\midrule
\multirow{6}{*}{Maverick} & Baseline, chunk & 0.18 & 14.7 / 65.3 & --- & --- & 0.173 & 1.63 & 26 & 50 & 0 \\
 & Baseline, CP & 0.16 & 13.0 / 67.0 & 89.5 & 1.00$\times$ & 0.151 & 0.34 & 26 & 50 & 0 \\
 & Sym. OBM, chunk & 0.35 & 28.2 / 51.8 & --- & --- & 0.183 & 3.46 & 35 & 69 & 0 \\
 & Asym. OBM, chunk & 0.20 & 15.8 / 64.2 & --- & --- & 0.227 & 2.10 & 35 & 69 & 0 \\
 & Asym. OBM, CP & 0.19 & 15.0 / 65.0 & 71.8 & 0.80$\times$ & 0.195 & 0.54 & 35 & 69 & 0 \\
 & Asym. OBM, CP + PB & 0.18 & 14.8 / 65.2 & 70.3 & 0.79$\times$ & 0.174 & 0.56 & 35 & 68 & 28 \\
\midrule
\multirow{6}{*}{V4-Pro} & Baseline, chunk & 0.39 & 31.2 / 48.8 & 60.5 & 1.00$\times$ & 0.179 & 0.52 & 33 & 66 & 0 \\
 & Baseline, CP & 0.39 & 31.2 / 48.8 & 60.5 & 1.00$\times$ & 0.161 & 0.31 & 33 & 66 & 0 \\
 & Sym. OBM, chunk & 0.83 & 66.2 / 13.8 & --- & --- & 0.374 & 5.25 & 42 & 83 & 0 \\
 & Asym. OBM, chunk & 0.75 & 60.3 / 19.7 & --- & --- & 0.267 & 3.45 & 42 & 84 & 0 \\
 & Asym. OBM, CP & 0.75 & 60.1 / 19.9 & 108.2 & 1.79$\times$ & 0.087 & 0.18 & 42 & 84 & 0 \\
 & Asym. OBM, CP + PB & 0.75 & 59.8 / 20.2 & 108.0 & 1.78$\times$ & 0.080 & 0.18 & 42 & 83 & 28 \\
\midrule
\multicolumn{11}{@{}l}{\emph{With prefix caching}}\\
\midrule
\multirow{4}{*}{405B} & Baseline, CP & 0.03 & 2.2 / 77.8 & 33.8 & 1.00$\times$ & 0.224 & 0.38 & 30 & 58 & 0 \\
 & Baseline, CP + PB & 0.02 & 1.3 / 78.7 & 34.1 & 1.01$\times$ & 0.043 & 0.57 & 29 & 51 & 94 \\
 & Asym. OBM, CP & 0.03 & 2.7 / 77.3 & 33.2 & 0.98$\times$ & 0.500 & 0.70 & 30 & 58 & 0 \\
 & Asym. OBM, CP + PB & 0.02 & 1.7 / 78.3 & 28.7 & 0.85$\times$ & 0.044 & 3.83 & 29 & 52 & 94 \\
\midrule
\multirow{4}{*}{Maverick} & Baseline, CP & 0.02 & 1.9 / 78.1 & 105.4 & 1.00$\times$ & 0.077 & 0.11 & 26 & 51 & 0 \\
 & Baseline, CP + PB & 0.02 & 1.2 / 78.8 & 106.6 & 1.01$\times$ & 0.036 & 0.10 & 25 & 42 & 94 \\
 & Asym. OBM, CP & 0.02 & 1.6 / 78.4 & 87.7 & 0.83$\times$ & 0.278 & 0.39 & 35 & 69 & 0 \\
 & Asym. OBM, CP + PB & 0.01 & 1.0 / 79.0 & 89.4 & 0.85$\times$ & 0.052 & 0.39 & 34 & 61 & 94 \\
\midrule
\multirow{4}{*}{V4-Pro} & Baseline, CP & 0.02 & 1.4 / 78.6 & 105.4 & 1.00$\times$ & 0.100 & 0.13 & 33 & 66 & 0 \\
 & Baseline, CP + PB & 0.01 & 0.7 / 79.3 & 106.2 & 1.01$\times$ & 0.050 & 0.19 & 33 & 60 & 94 \\
 & Asym. OBM, CP & 0.06 & 4.9 / 75.1 & 401.2 & 3.80$\times$ & 0.086 & 0.14 & 42 & 84 & 0 \\
 & Asym. OBM, CP + PB & 0.04 & 3.2 / 76.8 & 390.5 & 3.70$\times$ & 0.064 & 0.16 & 42 & 76 & 94 \\
\bottomrule
\end{tabular}
\end{table*}

\paragraph{Long prompts need CP.} Without prefix caching (\autoref{tab:e2e}, top), every \Line{} configuration that chunks misses the 1\,s TTFT objective at any load: its p99 TTFT is 2.10--5.25\,s at 80\% load, set by the 20k--32k-token prompts that one unit needs seconds to prefill. The baseline meets it with chunking only on V4-Pro, whose 8,192-token steps take about 0.1\,s because its attention is cheap; there chunking sustains the same rate as CP. With CP, the asymmetric \Line{} meets all three objectives on all three models, with p99 TTFT of 0.18--0.66\,s at 80\% load, and sustains 0.95$\times$ the baseline's output rate on 405B, 0.80$\times$ on Maverick and 1.79$\times$ on V4-Pro. These ratios lie between \autoref{tab:main}'s prefill ratios (0.94$\times$, 0.71$\times$, 0.88$\times$) and the decode ratios above (0.99$\times$, 0.84$\times$, 4.17$\times$), weighted by the share of accelerators each phase needs; V4-Pro's is set by the baseline's decode layout, as explained above. TBT and the first gap stay within their objectives in all rows (p99 of 25--42\,ms and 42--84\,ms); both are set by the decode line.

\paragraph{Prefix caching moves the bottleneck to decode.} With prefix caching (\autoref{tab:e2e}, bottom), the prefill pool shrinks to 1--6\% of the accelerators and the output rate rises 1.2-fold (Maverick) to 3.7-fold (V4-Pro with \Line{}). The asymmetric \Line{} then reaches 0.98$\times$ the baseline on 405B, 0.83$\times$ on Maverick and 3.80$\times$ on V4-Pro, close to the decode ratios. These rows are decode-bound, so a baseline with faster HBM (\autoref{sec:eval}) would shift them in its favor. The separate prefill pool now also pays for moving each conversation's cached KV. On Maverick, the transfers keep the pool's NICs 97--100\% busy at the reported rates, so its rate is set by the network as much as by decode; on 405B they keep them 57--73\% busy, and on V4-Pro, whose KV is small, 5\%.

\paragraph{Piggybacking buys median latency, not throughput.} Without caching, piggybacking takes only the short first turns (28\% of requests) and changes the rate by 2\% or less. With caching it takes 94\% of requests. At the load at which \autoref{tab:e2e} measures the separate pool, it cuts the median TTFT from 0.22 to 0.04\,s (baseline) and from 0.50 to 0.05\,s (\Line{}) on 405B, from 0.08 to 0.04\,s and from 0.28 to 0.05\,s on Maverick, and from 0.10 to 0.05\,s and from 0.09 to 0.06\,s on V4-Pro; for 405B and Maverick it also avoids moving 24 and 9.2\,MB of cached KV per new token. It raises the sustainable rate by at most 2\%, because the piggybacked tokens use decode slots. And it can hurt the tail: when the decode line is full, prompts fall back to a prefill pool that was sized for the long prompts only. On 405B, the fallbacks raise the baseline's p99 TTFT from 0.38 to 0.58\,s at the same load; on the asymmetric \Line{}, whose small prefill pool has long passes, they push it to 6.1\,s, so the rate at the objective drops by 14\% against a separate pool. Piggybacking is therefore worth its complexity for median latency and network traffic, and it needs a fallback pool sized for load peaks rather than for the average.

\section{Related Work}
\label{sec:related}

\paragraph{Disaggregated serving.} DistServe~\cite{Zhong2024}, Splitwise~\cite{patel2024splitwise} and Mooncake~\cite{mooncake} run prefill and decode on separate pools and move the KV between them; Sarathi-Serve~\cite{agrawal2024sarathi} instead mixes chunked prefill into decode batches. All keep the weights in every pool's HBM. \Line{} keeps the separation and removes the weights; piggybacking is Sarathi's idea applied to a broadcast line, where it also avoids moving cached KV.

\paragraph{Long-context prefill.} Ring attention~\cite{liu2024ringattention} spreads a long sequence over devices and overlaps the KV exchange with attention; we use it with load-balanced striping~\cite{brandon2023striped} and show that on a push stream it needs larger shards than the fiber knee allows at full rate. Prefix caching~\cite{Kwon2023,mooncake,preble} reuses the KV of shared prefixes and conversations; it changes where prefill should run.

\paragraph{Weight streaming.} Fiber Memory~\cite{fiber} keeps weights in a recirculating fiber loop and \Line{}~\cite{obm} broadcasts them over an open line, both for decode. Wafer-scale and SRAM-rich accelerators~\cite{lie2023cerebras} stream weights through large on-chip memories. Our analysis is a roofline~\cite{williams2009roofline} in which the bandwidth roof is set by choice and the compute knee is a hard limit.

\section{Conclusion}
\label{sec:conclusion}

Prefill on an optical broadcast is limited by how many tokens an accelerator can hold while the weights stream by, not by how fast they arrive. Because throughput at the knee does not depend on the fiber rate, the remedy is to slow the fiber: it costs no throughput and buys a batch large enough to hide context parallelism's communication, to keep MoE experts busy, and to split the line into sublines. What it costs is on-chip capacity for the stationary activations, and that is the figure an activation-stationary accelerator must be designed for. Chunking alone works at any rate but leaves long prompts waiting for seconds behind lockstep slack; context parallelism with a slow fiber prefills them in one pass. With prefix caching, chat prefill becomes small, and running it on the decode line cuts its median latency by up to 11$\times$, provided a fallback pool absorbs the peaks. Together with the decode results of Atmer et al.~\cite{obm}, this lets an \Line{} serve both phases of LLM inference without weight HBM.

\begin{acks}
This work was supported by the Swedish Foundation for Strategic Research grant FUS21-0067.
\end{acks}

\bibliographystyle{ACM-Reference-Format}
\bibliography{references,followup_refs}

@misc{obm,
  author        = {Atmer, Hannah and Yao, Yuan and Voigt, Thiemo and Kaxiras, Stefanos},
  title         = {Broadcast, Don't Replicate: Eliminating Weight {HBM} in Datacenter {LLM} Serving},
  year          = {2026},
  eprint        = {2611.17097},
  archivePrefix = {arXiv},
  primaryClass  = {cs.AR},
  url           = {https://arxiv.org/abs/2611.17097}
}

@inproceedings{agrawal2024sarathi,
  author    = {Agrawal, Amey and Kedia, Nitin and Panwar, Ashish and Mohan, Jayashree and Kwatra, Nipun and Gulavani, Bhargav S. and Tumanov, Alexey and Ramjee, Ramachandran},
  title     = {Taming Throughput-Latency Tradeoff in {LLM} Inference with {Sarathi-Serve}},
  booktitle = {18th USENIX Symposium on Operating Systems Design and Implementation (OSDI 24)},
  pages     = {117--134},
  year      = {2024},
  publisher = {USENIX Association},
  url       = {https://www.usenix.org/conference/osdi24/presentation/agrawal}
}

@inproceedings{patel2024splitwise,
  author    = {Patel, Pratyush and Choukse, Esha and Zhang, Chaojie and Shah, Aashaka and Goiri, {\'I}{\~n}igo and Maleki, Saeed and Bianchini, Ricardo},
  title     = {Splitwise: Efficient Generative {LLM} Inference Using Phase Splitting},
  booktitle = {Proceedings of the 51st Annual International Symposium on Computer Architecture (ISCA)},
  pages     = {118--132},
  year      = {2024},
  doi       = {10.1109/ISCA59077.2024.00019}
}

@inproceedings{liu2024ringattention,
  author    = {Liu, Hao and Zaharia, Matei and Abbeel, Pieter},
  title     = {Ring Attention with Blockwise Transformers for Near-Infinite Context},
  booktitle = {International Conference on Learning Representations (ICLR)},
  year      = {2024},
  url       = {https://openreview.net/forum?id=WsRHpHH4s0}
}

@misc{brandon2023striped,
  author        = {Brandon, William and Nrusimha, Aniruddha and Qian, Kevin and Ankner, Zachary and Jin, Tian and Song, Zhiye and Ragan-Kelley, Jonathan},
  title         = {Striped Attention: Faster Ring Attention for Causal Transformers},
  year          = {2023},
  eprint        = {2311.09431},
  archivePrefix = {arXiv},
  primaryClass  = {cs.LG},
  url           = {https://arxiv.org/abs/2311.09431}
}

@inproceedings{jouppi2023tpuv4,
  author    = {Jouppi, Norm and Kurian, George and Li, Sheng and Ma, Peter and Nagarajan, Rahul and Nai, Lifeng and Patil, Nishant and Subramanian, Suvinay and Swing, Andy and Towles, Brian and Young, Clifford and Zhou, Xiang and Zhou, Zongwei and Patterson, David},
  title     = {{TPU v4}: An Optically Reconfigurable Supercomputer for Machine Learning with Hardware Support for Embeddings},
  booktitle = {Proceedings of the 50th Annual International Symposium on Computer Architecture (ISCA)},
  year      = {2023},
  doi       = {10.1145/3579371.3589350}
}

@misc{amd_cdna3,
  author       = {{AMD}},
  title        = {{AMD} {CDNA} 3 Architecture White Paper},
  year         = {2023},
  howpublished = {White paper},
  url          = {https://www.amd.com/content/dam/amd/en/documents/instinct-tech-docs/white-papers/amd-cdna-3-white-paper.pdf}
}

@misc{llama3,
      title={The Llama 3 Herd of Models}, 
      author={Aaron Grattafiori and Abhimanyu Dubey and Abhinav Jauhri and Abhinav Pandey and Abhishek Kadian and Ahmad Al-Dahle and Aiesha Letman and Akhil Mathur and Alan Schelten and Alex Vaughan and Amy Yang and Angela Fan and Anirudh Goyal and Anthony Hartshorn and Aobo Yang and Archi Mitra and Archie Sravankumar and Artem Korenev and Arthur Hinsvark and Arun Rao and Aston Zhang and Aurelien Rodriguez and Austen Gregerson and Ava Spataru and Baptiste Roziere and Bethany Biron and Binh Tang and Bobbie Chern and Charlotte Caucheteux and Chaya Nayak and Chloe Bi and Chris Marra and Chris McConnell and Christian Keller and Christophe Touret and Chunyang Wu and Corinne Wong and Cristian Canton Ferrer and Cyrus Nikolaidis and Damien Allonsius and Daniel Song and Danielle Pintz and Danny Livshits and Danny Wyatt and David Esiobu and Dhruv Choudhary and Dhruv Mahajan and Diego Garcia-Olano and Diego Perino and Dieuwke Hupkes and Egor Lakomkin and Ehab AlBadawy and Elina Lobanova and Emily Dinan and Eric Michael Smith and Filip Radenovic and Francisco Guzmán and Frank Zhang and Gabriel Synnaeve and Gabrielle Lee and Georgia Lewis Anderson and Govind Thattai and Graeme Nail and Gregoire Mialon and Guan Pang and Guillem Cucurell and Hailey Nguyen and Hannah Korevaar and Hu Xu and Hugo Touvron and Iliyan Zarov and Imanol Arrieta Ibarra and Isabel Kloumann and Ishan Misra and Ivan Evtimov and Jack Zhang and Jade Copet and Jaewon Lee and Jan Geffert and Jana Vranes and Jason Park and Jay Mahadeokar and Jeet Shah and Jelmer van der Linde and Jennifer Billock and Jenny Hong and Jenya Lee and Jeremy Fu and Jianfeng Chi and Jianyu Huang and Jiawen Liu and Jie Wang and Jiecao Yu and Joanna Bitton and Joe Spisak and Jongsoo Park and Joseph Rocca and Joshua Johnstun and Joshua Saxe and Junteng Jia and Kalyan Vasuden Alwala and Karthik Prasad and Kartikeya Upasani and Kate Plawiak and Ke Li and Kenneth Heafield and Kevin Stone and Khalid El-Arini and Krithika Iyer and Kshitiz Malik and Kuenley Chiu and Kunal Bhalla and Kushal Lakhotia and Lauren Rantala-Yeary and Laurens van der Maaten and Lawrence Chen and Liang Tan and Liz Jenkins and Louis Martin and Lovish Madaan and Lubo Malo and Lukas Blecher and Lukas Landzaat and Luke de Oliveira and Madeline Muzzi and Mahesh Pasupuleti and Mannat Singh and Manohar Paluri and Marcin Kardas and Maria Tsimpoukelli and Mathew Oldham and Mathieu Rita and Maya Pavlova and Melanie Kambadur and Mike Lewis and Min Si and Mitesh Kumar Singh and Mona Hassan and Naman Goyal and Narjes Torabi and Nikolay Bashlykov and Nikolay Bogoychev and Niladri Chatterji and Ning Zhang and Olivier Duchenne and Onur Çelebi and Patrick Alrassy and Pengchuan Zhang and Pengwei Li and Petar Vasic and Peter Weng and Prajjwal Bhargava and Pratik Dubal and Praveen Krishnan and Punit Singh Koura and Puxin Xu and Qing He and Qingxiao Dong and Ragavan Srinivasan and Raj Ganapathy and Ramon Calderer and Ricardo Silveira Cabral and Robert Stojnic and Roberta Raileanu and Rohan Maheswari and Rohit Girdhar and Rohit Patel and Romain Sauvestre and Ronnie Polidoro and Roshan Sumbaly and Ross Taylor and Ruan Silva and Rui Hou and Rui Wang and Saghar Hosseini and Sahana Chennabasappa and Sanjay Singh and Sean Bell and Seohyun Sonia Kim and Sergey Edunov and Shaoliang Nie and Sharan Narang and Sharath Raparthy and Sheng Shen and Shengye Wan and Shruti Bhosale and Shun Zhang and Simon Vandenhende and Soumya Batra and Spencer Whitman and Sten Sootla and Stephane Collot and Suchin Gururangan and Sydney Borodinsky and Tamar Herman and Tara Fowler and Tarek Sheasha and Thomas Georgiou and Thomas Scialom and Tobias Speckbacher and Todor Mihaylov and Tong Xiao and Ujjwal Karn and Vedanuj Goswami and Vibhor Gupta and Vignesh Ramanathan and Viktor Kerkez and Vincent Gonguet and Virginie Do and Vish Vogeti and Vítor Albiero and Vladan Petrovic and Weiwei Chu and Wenhan Xiong and Wenyin Fu and Whitney Meers and Xavier Martinet and Xiaodong Wang and Xiaofang Wang and Xiaoqing Ellen Tan and Xide Xia and Xinfeng Xie and Xuchao Jia and Xuewei Wang and Yaelle Goldschlag and Yashesh Gaur and Yasmine Babaei and Yi Wen and Yiwen Song and Yuchen Zhang and Yue Li and Yuning Mao and Zacharie Delpierre Coudert and Zheng Yan and Zhengxing Chen and Zoe Papakipos and Aaditya Singh and Aayushi Srivastava and Abha Jain and Adam Kelsey and Adam Shajnfeld and Adithya Gangidi and Adolfo Victoria and Ahuva Goldstand and Ajay Menon and Ajay Sharma and Alex Boesenberg and Alexei Baevski and Allie Feinstein and Amanda Kallet and Amit Sangani and Amos Teo and Anam Yunus and Andrei Lupu and Andres Alvarado and Andrew Caples and Andrew Gu and Andrew Ho and Andrew Poulton and Andrew Ryan and Ankit Ramchandani and Annie Dong and Annie Franco and Anuj Goyal and Aparajita Saraf and Arkabandhu Chowdhury and Ashley Gabriel and Ashwin Bharambe and Assaf Eisenman and Azadeh Yazdan and Beau James and Ben Maurer and Benjamin Leonhardi and Bernie Huang and Beth Loyd and Beto De Paola and Bhargavi Paranjape and Bing Liu and Bo Wu and Boyu Ni and Braden Hancock and Bram Wasti and Brandon Spence and Brani Stojkovic and Brian Gamido and Britt Montalvo and Carl Parker and Carly Burton and Catalina Mejia and Ce Liu and Changhan Wang and Changkyu Kim and Chao Zhou and Chester Hu and Ching-Hsiang Chu and Chris Cai and Chris Tindal and Christoph Feichtenhofer and Cynthia Gao and Damon Civin and Dana Beaty and Daniel Kreymer and Daniel Li and David Adkins and David Xu and Davide Testuggine and Delia David and Devi Parikh and Diana Liskovich and Didem Foss and Dingkang Wang and Duc Le and Dustin Holland and Edward Dowling and Eissa Jamil and Elaine Montgomery and Eleonora Presani and Emily Hahn and Emily Wood and Eric-Tuan Le and Erik Brinkman and Esteban Arcaute and Evan Dunbar and Evan Smothers and Fei Sun and Felix Kreuk and Feng Tian and Filippos Kokkinos and Firat Ozgenel and Francesco Caggioni and Frank Kanayet and Frank Seide and Gabriela Medina Florez and Gabriella Schwarz and Gada Badeer and Georgia Swee and Gil Halpern and Grant Herman and Grigory Sizov and Guangyi Zhang and Guna Lakshminarayanan and Hakan Inan and Hamid Shojanazeri and Han Zou and Hannah Wang and Hanwen Zha and Haroun Habeeb and Harrison Rudolph and Helen Suk and Henry Aspegren and Hunter Goldman and Hongyuan Zhan and Ibrahim Damlaj and Igor Molybog and Igor Tufanov and Ilias Leontiadis and Irina-Elena Veliche and Itai Gat and Jake Weissman and James Geboski and James Kohli and Janice Lam and Japhet Asher and Jean-Baptiste Gaya and Jeff Marcus and Jeff Tang and Jennifer Chan and Jenny Zhen and Jeremy Reizenstein and Jeremy Teboul and Jessica Zhong and Jian Jin and Jingyi Yang and Joe Cummings and Jon Carvill and Jon Shepard and Jonathan McPhie and Jonathan Torres and Josh Ginsburg and Junjie Wang and Kai Wu and Kam Hou U and Karan Saxena and Kartikay Khandelwal and Katayoun Zand and Kathy Matosich and Kaushik Veeraraghavan and Kelly Michelena and Keqian Li and Kiran Jagadeesh and Kun Huang and Kunal Chawla and Kyle Huang and Lailin Chen and Lakshya Garg and Lavender A and Leandro Silva and Lee Bell and Lei Zhang and Liangpeng Guo and Licheng Yu and Liron Moshkovich and Luca Wehrstedt and Madian Khabsa and Manav Avalani and Manish Bhatt and Martynas Mankus and Matan Hasson and Matthew Lennie and Matthias Reso and Maxim Groshev and Maxim Naumov and Maya Lathi and Meghan Keneally and Miao Liu and Michael L. Seltzer and Michal Valko and Michelle Restrepo and Mihir Patel and Mik Vyatskov and Mikayel Samvelyan and Mike Clark and Mike Macey and Mike Wang and Miquel Jubert Hermoso and Mo Metanat and Mohammad Rastegari and Munish Bansal and Nandhini Santhanam and Natascha Parks and Natasha White and Navyata Bawa and Nayan Singhal and Nick Egebo and Nicolas Usunier and Nikhil Mehta and Nikolay Pavlovich Laptev and Ning Dong and Norman Cheng and Oleg Chernoguz and Olivia Hart and Omkar Salpekar and Ozlem Kalinli and Parkin Kent and Parth Parekh and Paul Saab and Pavan Balaji and Pedro Rittner and Philip Bontrager and Pierre Roux and Piotr Dollar and Polina Zvyagina and Prashant Ratanchandani and Pritish Yuvraj and Qian Liang and Rachad Alao and Rachel Rodriguez and Rafi Ayub and Raghotham Murthy and Raghu Nayani and Rahul Mitra and Rangaprabhu Parthasarathy and Raymond Li and Rebekkah Hogan and Robin Battey and Rocky Wang and Russ Howes and Ruty Rinott and Sachin Mehta and Sachin Siby and Sai Jayesh Bondu and Samyak Datta and Sara Chugh and Sara Hunt and Sargun Dhillon and Sasha Sidorov and Satadru Pan and Saurabh Mahajan and Saurabh Verma and Seiji Yamamoto and Sharadh Ramaswamy and Shaun Lindsay and Sheng Feng and Shenghao Lin and Shengxin Cindy Zha and Shishir Patil and Shiva Shankar and Shuqiang Zhang and Sinong Wang and Sneha Agarwal and Soji Sajuyigbe and Soumith Chintala and Stephanie Max and Stephen Chen and Steve Kehoe and Steve Satterfield and Sudarshan Govindaprasad and Sumit Gupta and Summer Deng and Sungmin Cho and Sunny Virk and Suraj Subramanian and Sy Choudhury and Sydney Goldman and Tal Remez and Tamar Glaser and Tamara Best and Thilo Koehler and Thomas Robinson and Tianhe Li and Tianjun Zhang and Tim Matthews and Timothy Chou and Tzook Shaked and Varun Vontimitta and Victoria Ajayi and Victoria Montanez and Vijai Mohan and Vinay Satish Kumar and Vishal Mangla and Vlad Ionescu and Vlad Poenaru and Vlad Tiberiu Mihailescu and Vladimir Ivanov and Wei Li and Wenchen Wang and Wenwen Jiang and Wes Bouaziz and Will Constable and Xiaocheng Tang and Xiaojian Wu and Xiaolan Wang and Xilun Wu and Xinbo Gao and Yaniv Kleinman and Yanjun Chen and Ye Hu and Ye Jia and Ye Qi and Yenda Li and Yilin Zhang and Ying Zhang and Yossi Adi and Youngjin Nam and Yu Wang and Yu Zhao and Yuchen Hao and Yundi Qian and Yunlu Li and Yuzi He and Zach Rait and Zachary DeVito and Zef Rosnbrick and Zhaoduo Wen and Zhenyu Yang and Zhiwei Zhao and Zhiyu Ma},
      year={2024},
      eprint={2407.21783},
      archivePrefix={arXiv},
      primaryClass={cs.AI},
      url={https://arxiv.org/abs/2407.21783}, 
}

@misc{sharechat,
      title={ShareChat: A Dataset of Chatbot Conversations in the Wild}, 
      author={Yueru Yan and Tuc Nguyen and Bo Su and Melissa Lieffers and Thai Le},
      year={2025},
      eprint={2512.17843},
      archivePrefix={arXiv},
      primaryClass={cs.CL},
      url={https://arxiv.org/abs/2512.17843}, 
}

@inproceedings{Kwon2023,
  author    = {Kwon, Woosuk and Li, Zhuohan and Zhuang, Siyuan and Sheng, Ying and Zheng, Lianmin and Yu, Cody Hao and Gonzalez, Joseph E. and Zhang, Hao and Stoica, Ion},
  title     = {Efficient Memory Management for Large Language Model Serving with PagedAttention},
  booktitle = {Proceedings of the 29th Symposium on Operating Systems Principles (SOSP)},
  pages     = {611--626},
  year      = {2023},
  publisher = {ACM},
  doi       = {10.1145/3600006.3613165}
}

@inproceedings{Zhong2024,
  author    = {Zhong, Yinmin and Liu, Shengyu and Chen, Junda and Hu, Jianbo and Zhu, Yibo and Liu, Xuanzhe and Jin, Xin and Zhang, Hao},
  title     = {{DistServe}: Disaggregating Prefill and Decoding for Goodput-optimized Large Language Model Serving},
  booktitle = {18th USENIX Symposium on Operating Systems Design and Implementation (OSDI 24)},
  pages     = {193--210},
  year      = {2024},
  publisher = {USENIX Association},
  url       = {https://www.usenix.org/conference/osdi24/presentation/zhong-yinmin}
}

@inproceedings{fiber,
  author    = {Atmer, Hannah and Yao, Yuan and Voigt, Thiemo and Kaxiras, Stefanos},
  title     = {Who Needs {DRAM}? We Have Fiber},
  booktitle = {Proceedings of the 25th ACM Workshop on Hot Topics in Networks (HotNets '26)},
  pages     = {1--9},
  year      = {2026},
  publisher = {Association for Computing Machinery},
  address   = {New York, NY, USA},
  location  = {Salt Lake City, UT, USA},
  doi       = {10.1145/3847290.3859938},
  url       = {https://doi.org/10.1145/3847290.3859938}
}

@misc{maverick,
  author       = {{Meta AI}},
  title        = {{The Llama 4 herd: The beginning of a new era of natively multimodal AI innovation}},
  howpublished = {Meta AI Blog},
  year         = {2025},
  url          = {https://ai.meta.com/blog/llama-4-multimodal-intelligence/},
}

@techreport{micron:hbm3e,
  author       = {{Micron Technology, Inc.}},
  title        = {{Micron HBM3E Product Brief: Introducing Memory Built for AI Innovation}},
  institution  = {Micron Technology, Inc.},
  year         = {2024},
  type         = {Product Brief},
  url          = {https://assets.micron.com/adobe/assets/urn:aaid:aem:b710d8f2-7f66-44c1-a234-456e2b986347/renditions/original/as/hbm3e-product-brief.pdf},
  urldate      = {2026-07-01}
}

@manual{Takada2023,
  title        = {{AMP-FL8611-OB-18} - O-band Optical Fiber Amplifier},
  author       = {{FiberLabs Inc.}},
  organization = {FiberLabs Inc.},
  year         = {2024},
  url          = {https://www.fiberlabs.com/wp2/wp-content/uploads/2024/09/AMP-FL8611-OB-18-DataSheet_1.1.2_en.pdf},

}

@article{Ahmed2021,
  author  = {Ahmed, Mostafa Gamal and Kim, Dongwook and Nandwana, Romesh Kumar and Elkholy, Ahmed and Lakshmikumar, Kadaba and Hanumolu, Pavan Kumar},
  title   = {A 16-Gb/s $-$11.6-dBm OMA Sensitivity 0.7-pJ/bit Optical Receiver in 65-nm CMOS Enabled by Duobinary Sampling},
  journal = {IEEE Journal of Solid-State Circuits},
  year    = {2021},
  volume  = {56},
  number  = {9},
  pages   = {2795--2803},
  doi     = {10.1109/JSSC.2021.3064248}
}

@article{Tan2023,
  author  = {Tan, Min and Xu, Jiang and Liu, Siyang and Feng, Junbo and Zhang, Hua and Yao, Chaonan and Chen, Shixi and Guo, Hangyu and Han, Gengshi and Wen, Zhanhao and Chen, Bao and He, Yu and Zheng, Xuqiang and Ming, Da and Tu, Yaowen and Fu, Qiang and Qi, Nan and Li, Dan and Geng, Li and Wen, Song and Yang, Fenghe and He, Huimin and Liu, Fengman and Xue, Haiyun and Wang, Yuhang and Qiu, Ciyuan and Mi, Guangcan and Li, Yanbo and Chang, Tianhai and Lai, Mingche and Zhang, Luo and Hao, Qinfen and Qin, Mengyuan},
  title   = {Co-packaged optics ({CPO}): status, challenges, and solutions},
  journal = {Frontiers of Optoelectronics},
  year    = {2023},
  volume  = {16},
  number  = {1},
  pages   = {1--40},
  doi     = {10.1007/s12200-022-00055-y}
}

@inproceedings{Pope2023,
  author    = {Pope, Reiner and Douglas, Sholto and Chowdhery, Aakanksha and Devlin, Jacob and Bradbury, James and Levskaya, Anselm and Heek, Jonathan and Xiao, Kefan and Agrawal, Shivani and Dean, Jeff},
  booktitle = {Proceedings of Machine Learning and Systems (MLSys)},
  volume    = {5},
  title     = {Efficiently Scaling Transformer Inference},
  year      = {2023},
  url       = {https://proceedings.mlsys.org/paper_files/paper/2023/file/c4be71ab8d24cdfb45e3d06dbfca2780-Paper-mlsys2023.pdf}
}

@article{lie2023cerebras,
  author  = {Sean Lie},
  title   = {Cerebras Architecture Deep Dive: First Look Inside the
             Hardware/Software Co-Design for Deep Learning},
  journal = {IEEE Micro},
  volume  = {43},
  number  = {3},
  pages   = {18--30},
  year    = {2023},
  doi     = {10.1109/MM.2023.3256384}
}

@article{williams2009roofline,
  author  = {Samuel Williams and Andrew Waterman and David Patterson},
  title   = {Roofline: An Insightful Visual Performance Model for Multicore
             Architectures},
  journal = {Communications of the ACM},
  volume  = {52},
  number  = {4},
  pages   = {65--76},
  year    = {2009},
  doi     = {10.1145/1498765.1498785}
}

@article{choquette2023hopper,
  author  = {Jack Choquette},
  title   = {{NVIDIA} {Hopper} {H100} {GPU}: Scaling Performance},
  journal = {IEEE Micro},
  volume  = {43},
  number  = {3},
  pages   = {9--17},
  year    = {2023},
  doi     = {10.1109/MM.2023.3256796}
}

@misc{deepseekv4,
  author       = {{DeepSeek-AI}},
  title        = {{DeepSeek-V4-Pro} and {DeepSeek-V4-Flash}: model cards and configurations},
  year         = {2026},
  howpublished = {Hugging Face model card},
  url          = {https://huggingface.co/deepseek-ai/DeepSeek-V4-Pro},
  note         = {Accessed: 2026-11-08}
}

@inproceedings{mooncake,
  author    = {Ruoyu Qin and Zheming Li and Weiran He and Jialei Cui and Feng Ren and Mingxing Zhang and Yongwei Wu and Weimin Zheng and Xinran Xu},
  title     = {Mooncake: Trading More Storage for Less Computation --- A {KVCache}-centric Architecture for Serving {LLM} Chatbot},
  booktitle = {23rd USENIX Conference on File and Storage Technologies (FAST 25)},
  publisher = {USENIX Association},
  year      = {2025},
  url       = {https://www.usenix.org/conference/fast25/presentation/qin}
}

@inproceedings{preble,
  author    = {Vikranth Srivatsa and Zijian He and Reyna Abhyankar and Dongming Li and Yiying Zhang},
  title     = {Preble: Efficient Distributed Prompt Scheduling for {LLM} Serving},
  booktitle = {International Conference on Learning Representations (ICLR)},
  year      = {2025},
  url       = {https://proceedings.iclr.cc/paper_files/paper/2025/hash/5bc342f48de8264779952fac378f96dc-Abstract-Conference.html}
}

@misc{Lu2022DSP,
  author       = {Yuchun Lu and Yan Zhuang},
  title        = {{DSP} and {FEC} Considerations for 800{GbE} and 1.6{TbE}},
  howpublished = {IEEE P802.3df Task Force},
  month        = feb,
  year         = {2022},
  url          = {https://grouper.ieee.org/groups/802/3/df/public/22_02/lu_3df_01b_220215.pdf}
}

\end{document}